\documentclass[11pt,a4paper]{article}
\usepackage{nexreport}

\usepackage{multirow}
\usepackage{tikz}
\usetikzlibrary{arrows.meta,positioning,shapes.geometric,fit,backgrounds,calc}

\definecolor{dmNavy}{HTML}{2B5C8F}
\definecolor{dmComp}{HTML}{2B5C8F}
\definecolor{dmCompFill}{HTML}{EAF2FA}
\definecolor{dmCompDark}{HTML}{1E4268}
\definecolor{dmComm}{HTML}{C47A1C}
\definecolor{dmCommFill}{HTML}{FDF4E3}
\definecolor{dmCommDark}{HTML}{8A520E}
\definecolor{dmOk}{HTML}{267A63}
\definecolor{dmOkFill}{HTML}{E8F5F0}
\definecolor{dmOkDark}{HTML}{1B5847}
\definecolor{dmAlert}{HTML}{B83B3B}
\definecolor{dmAlertFill}{HTML}{FDECEC}
\definecolor{dmAlertDark}{HTML}{8C2626}
\definecolor{dmSlate}{HTML}{1E293B}
\definecolor{dmMuted}{HTML}{526071}
\definecolor{dmGrayFill}{HTML}{F5F7FA}
\definecolor{dmMidFill}{HTML}{E2E8F0}
\definecolor{dmBorder}{HTML}{94A3B8}

\usepackage[titles]{tocloft}

\makeatletter
\newcommand{\printreporttoc}{%
  \clearpage
  \begingroup
    \setcounter{tocdepth}{2}%
    \setlength{\parskip}{0pt}%
    \setlength{\cftbeforesecskip}{5pt}%
    \setlength{\cftbeforesubsecskip}{1.2pt}%
    \noindent{\sffamily\large\bfseries\color{black} Contents\par}%
    \vspace{2mm}%
    {\color{NexAccent}\hrule height 0.4pt}%
    \vspace{3.5mm}%
    {\small\linespread{1.05}\selectfont\@starttoc{toc}}%
  \endgroup
  \clearpage
}
\makeatother
\usepackage{xspace}

\newcommand{\dmodel}{DModel\xspace}

\newcommand{\nexThreeLarge}{Nex~N3-266B\xspace}

\newcommand{\nThreeLarge}{N3-266B\xspace}
\newcommand{\nexThreeSmall}{Nex~N3-30B\xspace}

\newcommand{\nThreeSmall}{N3-30B\xspace}
\newcommand{\nexTwoSix}{Nex~N2.6\xspace}
\newcommand{\nTwoSix}{N2.6\xspace}

\usepackage[normalem]{ulem}

\renewcommand{\reporttitle}{\dmodel}
\renewcommand{\reportsubtitle}{Scheduling Communication-Computation Overlap for Hybrid-Parallel Foundation Model Training}
\renewcommand{\reportauthors}{
Zhixin Wang \quad 
Junwei Chen \quad 
Lantian Zhang \quad
Hanning Wang \quad
Zhaocheng Li \quad
Yaling Liang \quad
Shun Ye \quad
Ruihang Zhang \quad
Tianyi Zhou \quad
Kang Yu \quad
Xiaohe Hu \quad
Siyuan Feng\footnote{Corresponding author} \quad
}
\renewcommand{\reportaffiliation}{Shanghai Innovation Institute}
\renewcommand{\reporturl}{}
\renewcommand{\reportlinklabel}{}

\begin{document}
\makenextitle
  {\includegraphics[width=16mm]{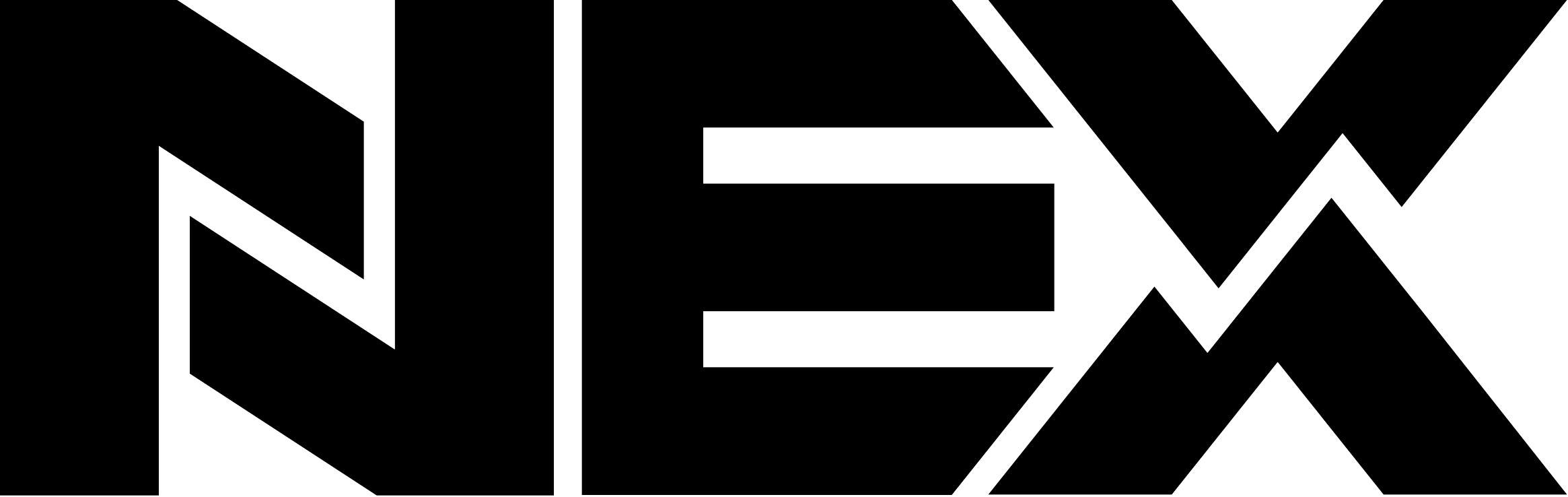}}
  {\includegraphics[width=36mm]{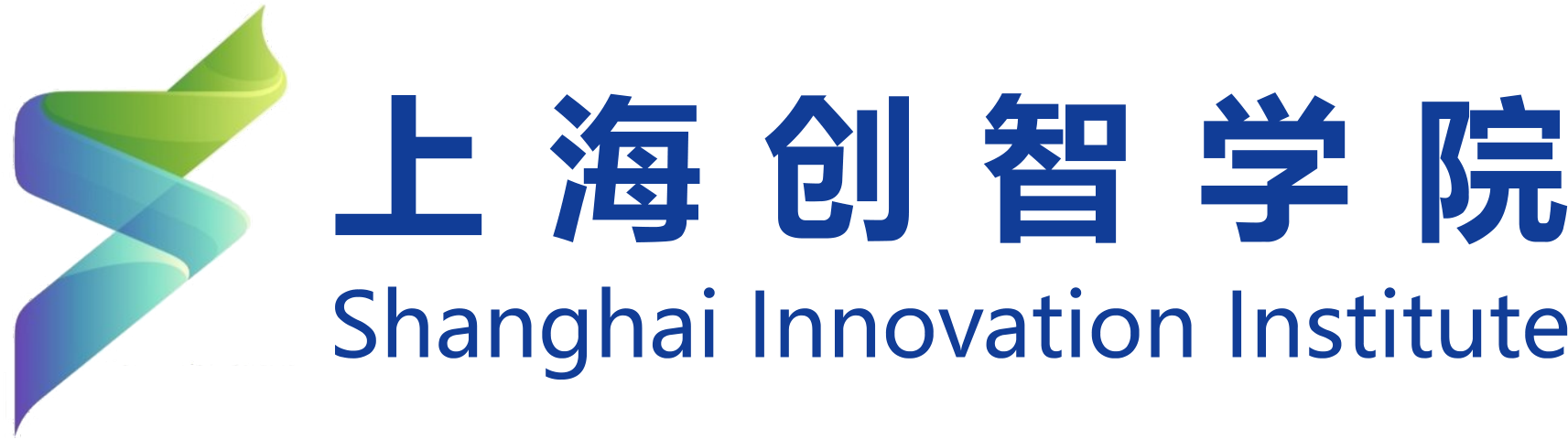}}

\begin{nexabstract}
Pretraining modern foundation models, which combine mixture-of-experts (MoE) layers, diverse attention mechanisms, multimodal encoders, and million-token contexts, requires both fast architectural iteration and high cluster throughput.
Communication across multiple parallelism dimensions (such as data, expert, and context parallelism) limits throughput in two ways: exposed transfers stall compute streams, whereas overlapped collectives occupy streaming multiprocessors (SMs) and degrade concurrent computation. In addition, coupling parallelization and kernel optimizations directly to model definitions impedes adaptation to new architectures.
We present \dmodel, a distributed training framework designed for coordinated communication overlap across the training step.
Rather than hiding communication within a single parallelism dimension, \dmodel schedules communication and memory transfers across all parallelism axes together to maximize compute-stream utilization.
It combines FSDP2 with prefetched SM-free all-gather and low-SM multi-buffered reduce-scatter over a unified memory pool, pipelined and megakernel expert parallelism, dependency-aware asynchronous context parallelism with chunked intermediate computation, and contention-aware offloading with selective activation checkpointing, eliminating synchronization stalls and avoiding SM contention with concurrent computation.
In addition, to keep model definitions independent of backend optimizations, \dmodel configures parallelism layouts externally and routes custom kernels (such as Triton and TileLang) through a configuration-driven backend dispatcher, enabling engineers and coding agents to add and verify new kernels without modifying the core runtime.
On Nex N3-266B, \dmodel reaches \textbf{97.7\%} weak scaling and \textbf{94.8\%} strong scaling efficiency from 256 to 1,024 GPUs, and it scales models up to 744B parameters to \textbf{1M-token} sequences on 256 GPUs while retaining \textbf{74.9--85.6\%} of their 8K throughput.
On 256--1,024 GPUs, \dmodel achieves \textbf{2.13--2.14$\times$} the throughput of TorchTitan and \textbf{2.58--2.64$\times$} that of Megatron-LM on Nex N3-266B. In steady-state training traces, \dmodel sustains \textbf{94.2\%} compute-stream utilization with only \textbf{0.79\%} exposed communication, with remaining idle time stemming primarily from sequence and MoE load imbalance.
\dmodel has powered the pretraining of Nex N3-30B and Nex N3-266B, as well as the post-training of Nex N2.6.
\end{nexabstract}

\vspace{1.5mm}
\noindent\begin{minipage}{\linewidth}
  \centering
  \captionsetup{skip=4pt,font={footnotesize,color=black},hypcap=false}
  \includegraphics[width=0.96\linewidth]{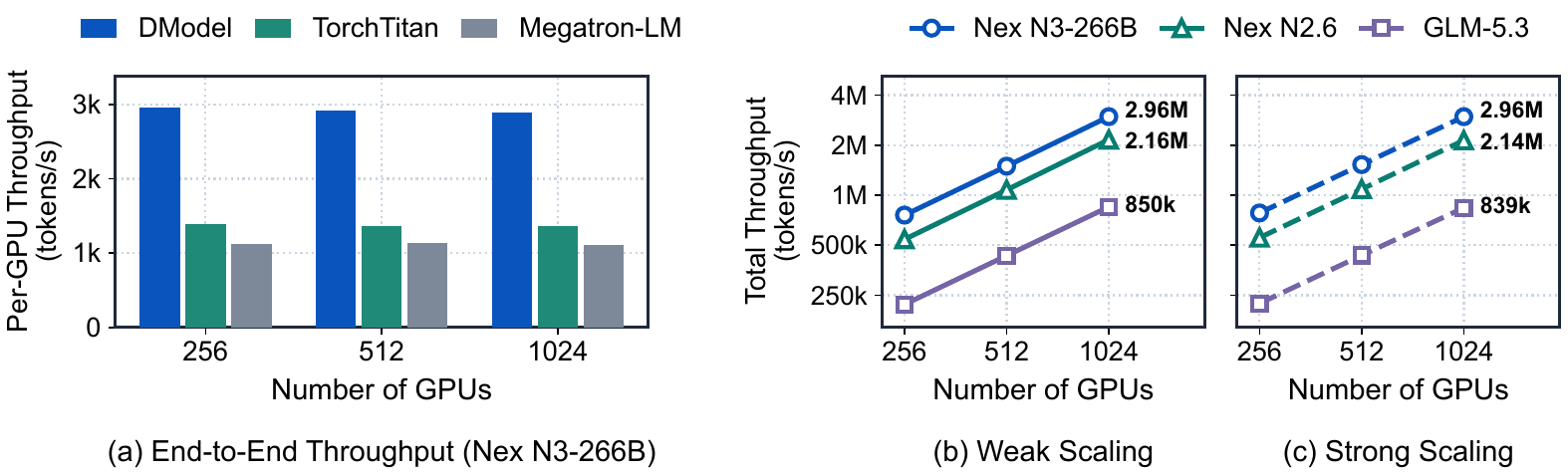}
  \captionof{figure}{\textbf{Key performance.} (a)~End-to-end training throughput on Nex N3-266B (8K context) across 256--1,024 GPUs, achieving 2.13--2.14$\times$ speedup over TorchTitan and 2.58--2.64$\times$ over Megatron-LM. (b--c)~Aggregate cluster throughput (total tokens/s, log scale) of \dmodel from 256 to 1,024 GPUs under weak and strong scaling across Nex N3-266B, Nex N2.6, and GLM-5.3, reaching up to 2.96M tokens/s with 96.5--99.4\% weak and 94.0--96.3\% strong scaling efficiency.}
  \label{fig:dmodel-hero}
\end{minipage}

\printreporttoc

\section{Introduction}
\label{sec:intro}

Modern foundation models continue to grow in both scale and architectural diversity, combining sparse mixture-of-experts (MoE) layers, diverse attention and recurrent mechanisms (including sliding-window, compressed sparse, latent, and linear attention), multimodal encoders, and million-token contexts~\cite{deepseekv4,glm53,glm53flash,qwen3,qwen35,kimilinear,yang2025gdn}. Pretraining these models across large GPU clusters imposes two central requirements on the training system. First, the system must sustain high hardware utilization as training scales, preventing the intensive communication of multi-dimensional parallelism from bottlenecking computation. Second, it must support fast architectural iteration, allowing engineers to introduce new model structures, precision formats, and specialized kernels without rewriting distributed execution logic.

Sustaining high hardware utilization at scale is difficult because communication across multiple parallelism dimensions degrades efficiency in two distinct ways. First, exposed communication directly stalls compute streams. Fully sharded data parallelism (FSDP) and ZeRO-3~\cite{rajbhandari2020zero,zhao2023pytorch,liang2025torchtitan} shard parameters and gradients across devices, requiring layer-wise all-gathers and reduce-scatters on every micro-batch; whenever limited prefetching, narrow overlap windows, or network jitter delay these transfers, waiting for parameter arrival or reduction-buffer reuse stalls the compute stream. Context parallelism (CP)~\cite{liu2024ringattention,jacobs2023ulysses} partitions long sequences across devices, where diverse attention and recurrent layers create distinct token dependencies and causal workload imbalance that expose inter-device communication and synchronization stalls. Expert parallelism (EP)~\cite{lepikhin2021gshard} introduces all-to-all token routing across GPUs whose tail latency can dominate step time. Second, even when communication is scheduled concurrently with computation, it still competes for shared GPU resources. Conventional collective kernels rely on GPU streaming multiprocessors (SMs) to move and reduce data, and additional kernels that pack, unpack, or cast tensors around each collective add further overhead. Running these kernels alongside compute steals SMs and memory bandwidth from active matrix multiplications and attention kernels, inflating compute latency even without visible synchronization stalls.

At the same time, coupling parallelization and kernel optimizations directly to model definitions slows iteration across new model architectures, precision formats, and evolving hardware backends. As foundation models incorporate new sparse attention patterns, multi-branch residual connections, and low-precision formats, embedding backend-specific implementations inside model layers makes every architectural change invasive. Adding or replacing specialized kernels, whether written in kernel languages such as Triton~\cite{tillet2019triton} and TileLang~\cite{wang2025tilelang} or integrated from optimized libraries such as FlashAttention~\cite{dao2022flashattention}, becomes tightly entangled with distributed hooks and training loops, increasing engineering cost and complicating numerical verification.

In this report, we present \dmodel, a distributed training framework designed for coordinated communication overlap across the training step while keeping model definitions independent of backend optimizations. Instead of optimizing communication overlap independently for each parallelism dimension, \dmodel coordinates communication and memory transfers jointly across data, context, and expert parallelism to maximize compute-stream utilization (Sections~\ref{sec:fsdp}--\ref{sec:memory}). For FSDP2, \dmodel combines decoupled dense and expert parameter sharding, SM-free all-gather and low-SM reduce-scatter built on RDMA and hardware copy engines, and a unified compute-stream memory pool with explicit use-order prefetching and multi-buffered gradient reductions, avoiding SM contention while eliminating memory fragmentation and stream stalls (Section~\ref{sec:fsdp}). For CP, it uses a unified zigzag layout with balanced sequence packing, dependency-aware asynchronous communication across dense, sparse, and linear attention, chunked intermediate computation that bounds indexer score tables and vocabulary logits independent of sequence length up to one million tokens, and load-balanced multimodal vision encoding (Section~\ref{sec:cp}). For EP, it hides MoE routing latency through wave-pipelined token exchange with shared-expert overlap and tile-pipelined unified megakernel execution (MegaMoE), paired with dynamic hot expert replication (Section~\ref{sec:ep}). For memory efficiency, it combines contention-aware offloading (Flex Comm and a streaming optimizer) with flexible selective activation checkpointing~\cite{korthikanti2023reducing} to reduce peak GPU memory without slowing training steps (Section~\ref{sec:memory}). For cluster resilience, \dmodel further incorporates a decoupled fault recovery subsystem that combines asynchronous host-memory snapshots with fast in-place replacement around a fixed logical topology without resharding (Section~\ref{sec:recovery}).

To support fast architectural iteration and provide the clean, isolated interfaces required by an AI-native system designed for coding agents, \dmodel decouples model structure, distributed parallelization, and operator execution through external configuration and a backend dispatcher (Section~\ref{sec:overview}). Model layers retain reference implementations for benchmarking and numerical verification, while this dispatcher uses device capability checks to bind either individual operations or entire modules to specialized kernels, communication backends, and hardware targets without modifying model code. Because parallel transformations are applied externally and operators remain isolated behind explicit interfaces, both engineers and coding agents can develop, profile, and verify custom kernels against captured training inputs on small models using only a few devices before validating throughput at full scale (Section~\ref{sec:ai-for-infra}).

To summarize, we make the following contributions:
\begin{itemize}
\item \textbf{Coordinated multi-dimensional overlap, memory efficiency, and resilience.} We jointly coordinate SM-free/low-SM FSDP2 with overlap scheduling, dependency-aware CP with chunked intermediates, pipelined and megakernel EP with hot expert replication, and contention-aware offloading with selective activation checkpointing (Sections~\ref{sec:fsdp}--\ref{sec:memory}), sustaining 94.2\% compute-stream utilization with only 0.79\% exposed communication in steady-state traces (Section~\ref{sec:eval-overlap}). We further support fast in-place fault recovery backed by asynchronous host-memory snapshots (Section~\ref{sec:recovery}).
\item \textbf{Decoupled backend dispatch and agent-assisted development.} We decouple model definitions, parallelization layouts, and backend execution through external configuration and a capability-checked backend dispatcher with reference fallbacks (Section~\ref{sec:overview}). Paired with single-replica mini-models, virtual data-parallel (DP) workload sampling, and offline replay, this interface enables engineers and coding agents to develop and verify custom kernels on a few devices before full-scale validation (Section~\ref{sec:ai-for-infra}).
\item \textbf{Large-scale evaluation, production deployment, and MoE training lessons.} Across MoE models up to 744B parameters, \dmodel achieves 96.5--99.4\% weak and 94.0--96.3\% strong scaling efficiency from 256 to 1,024 GPUs (97.7\% and 94.8\% on Nex N3-266B), delivers 2.13--2.14$\times$ and 2.58--2.64$\times$ higher throughput than TorchTitan and Megatron-LM on Nex N3-266B, and retains 74.9--85.6\% of 8K throughput at 1M-token contexts on 256 GPUs (Section~\ref{sec:eval}). \dmodel has powered the pretraining of Nex N3-30B and Nex N3-266B as well as the post-training of Nex N2.6, from which we distill practical parallelism lessons for large-scale MoE training (Section~\ref{sec:lessons}).
\end{itemize}
\section{Overview}
\label{sec:overview}

\begin{figure}[t]
  \centering
  \includegraphics[width=\linewidth]{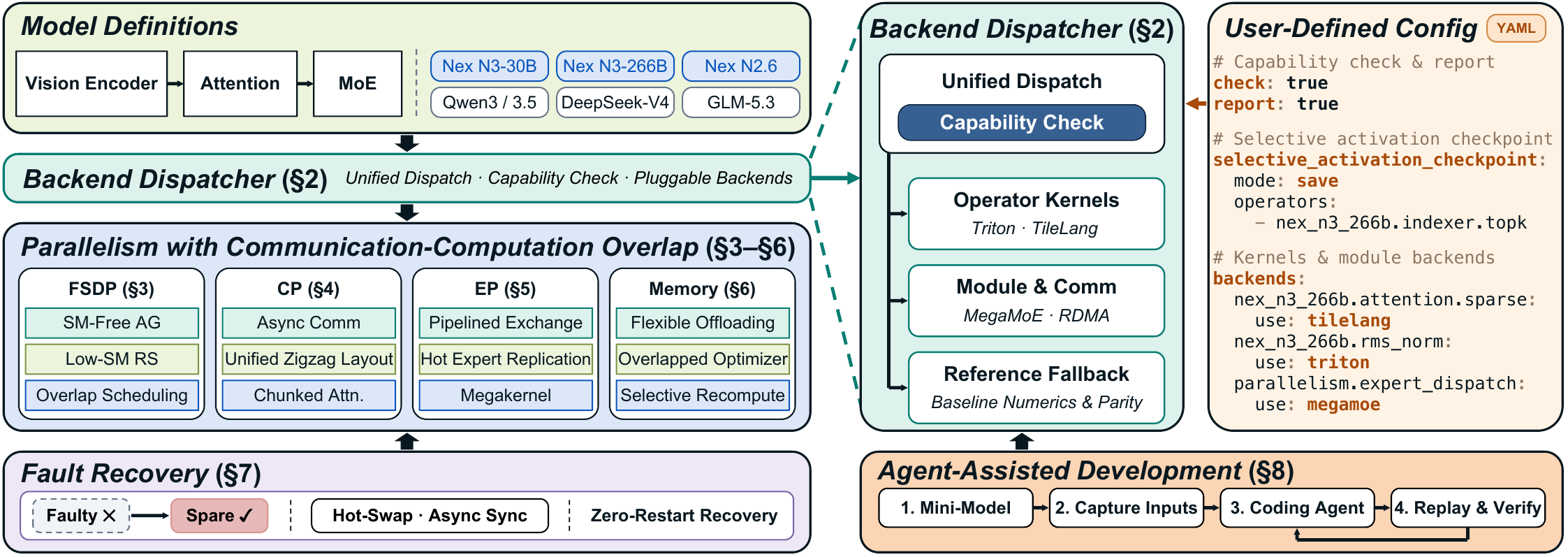}
  \caption{\textbf{Overview of the \dmodel training framework.} Left: the three-layer architecture spanning model definitions, backend dispatch (Section~\ref{sec:overview-dispatcher}), parallel execution and memory management (Sections~\ref{sec:fsdp}--\ref{sec:memory}), and fault recovery (Section~\ref{sec:recovery}). Right: the expanded backend dispatcher, an example YAML configuration, and the Agent-Assisted Development workflow (Section~\ref{sec:ai-for-infra}).}
  \label{fig:dmodel-overview}
\end{figure}

Figure~\ref{fig:dmodel-overview} illustrates the overall architecture of \dmodel. To sustain high hardware utilization across large GPU clusters while supporting fast architectural iteration, \dmodel organizes training into three layers. Backend-independent \emph{model definitions} specify what each layer computes, a unified \emph{backend dispatcher} binds explicit interfaces to concrete execution implementations, and a coordinated \emph{parallelism layer} schedules communication-computation overlap across data (Section~\ref{sec:fsdp}), context (Section~\ref{sec:cp}), and expert (Section~\ref{sec:ep}) parallelism, as well as memory management (Section~\ref{sec:memory}). Alongside this core stack, a decoupled \emph{fault recovery} component maintains continuous training through in-place node replacement (Section~\ref{sec:recovery}), while an \emph{agent-assisted development} workflow enables engineers and coding agents to optimize and verify custom backends using minimal GPU resources (Section~\ref{sec:ai-for-infra}).

\subsection{Modular Architecture and the Backend Dispatcher}
\label{sec:overview-dispatcher}

A central goal of \dmodel is to keep model definitions independent of distributed schedules and hardware implementations. At the top layer of Figure~\ref{fig:dmodel-overview}, model definitions specify network structure and forward computation across vision encoders, diverse attention layers, and MoE blocks, rather than hardcoding custom kernels or distributed communication into model code. This separation allows a single framework to support diverse foundation model families, including Nex N3-30B, Nex N3-266B, Nex N2.6, Qwen3 and Qwen3.5, DeepSeek-V4, and GLM-5.3, while parallelization and memory policies are applied through external configuration.

The backend dispatcher exposes named interfaces with explicit tensor contracts between model definitions and distributed execution. Guided by user-defined YAML configuration (Figure~\ref{fig:dmodel-overview}, right) and device capability checks, it binds each interface to one of three backend categories. Operator kernels (e.g., Triton, TileLang, or \texttt{torch.compile}) accelerate individual operations. Module and communication backends, such as MegaMoE (Section~\ref{sec:ep}) and RDMA transports (Section~\ref{sec:fsdp}), modify parameter layouts, module state, or collective execution. Reference fallbacks provide portable baselines for numerical verification and porting to new hardware.

This interface boundary also simplifies policy integration and kernel development. Memory policies such as selective activation checkpointing (Section~\ref{sec:memory}) attach to logical operator names, keeping recomputation behavior consistent across backends. Likewise, explicit contracts and reference fallbacks support the agent-assisted development workflow (Section~\ref{sec:ai-for-infra}), where engineers and coding agents capture inputs on a mini-model, verify candidate kernels through offline replay, and register validated backends without modifying model or runtime code.

\subsection{Parallelism with Communication-Computation Overlap}
\label{sec:overview-overlap}

\dmodel coordinates parallelism and memory management (Sections~\ref{sec:fsdp}--\ref{sec:memory}) so that communication and memory transfers remain hidden behind computation without competing for GPU SMs or shared interconnect links:
\begin{itemize}
  \item \textbf{Fully Sharded Data Parallelism (Section~\ref{sec:fsdp})} pairs SM-free all-gather and low-SM reduce-scatter built on RDMA and hardware copy engines with a unified compute-stream memory pool, explicit intra-layer use-order parameter prefetching, and bounded FIFO multi-buffering for backward reductions.
  \item \textbf{Context Parallelism (Section~\ref{sec:cp})} applies a single unified zigzag sequence layout across all layers, tailors asynchronous communication to each attention operator's minimal token dependency, chunks attention intermediates and output logits to keep memory independent of sequence length up to one million tokens, and balances variable-cost multimodal vision encoding.
  \item \textbf{Expert Parallelism (Section~\ref{sec:ep})} replaces blocking all-to-all token routing with pipelined token exchange and expert computation fused into the persistent MegaMoE kernel, while dynamically replicating hot expert weights to balance skewed token routing and eliminate straggler stalls.
  \item \textbf{Memory Management (Section~\ref{sec:memory})} combines selective activation checkpointing with contention-aware asynchronous offloading, pausing CPU-GPU transfers during heavy inter-node traffic and streaming optimizer updates in consumption order to reduce peak GPU memory without slowing training steps.
\end{itemize}

Across these components, \dmodel also coordinates shared GPU and interconnect resources, such as executing FSDP data movement via RDMA and copy engines to preserve SMs for concurrent computation and pausing PCIe offloading during heavy inter-node traffic. To sustain long training runs without affecting step throughput, it runs a decoupled fault recovery component outside the training step path (Section~\ref{sec:recovery}). This component combines asynchronous host memory snapshots with in-place node replacement using warm spares under a fixed logical topology, enabling training to resume without job restarts or resharding.
\section{FSDP with Compute-Aware Collective Scheduling}
\label{sec:fsdp}

\begin{figure}[!htb]
  \centering
  \includegraphics[width=\textwidth]{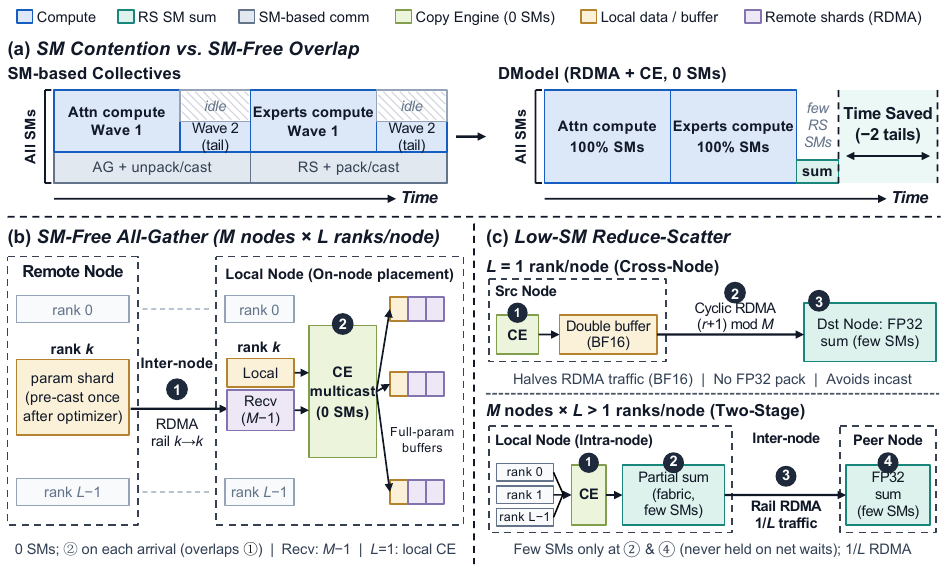}
    \caption{\textbf{SM-free and low-SM collective communication in \dmodel{}.}
    (a)~SM-based collectives and packing, unpacking, and casting kernels contend for GPU SMs, which can spill concurrent attention and expert computation into extra tail waves (left); executing data movement via RDMA and copy engines leaves all SMs for computation during transfers to avoid such contention-induced tail waves, with SMs used only briefly for gradient summation (right).
    (b)~SM-free all-gather: parameter shards pre-cast once after each optimizer step are written across nodes via same-rail one-sided RDMA and multicast by copy engines across local ranks into full-parameter buffers upon arrival.
    (c)~Low-SM reduce-scatter: for groups with $L=1$ (top) and $L>1$ (bottom) ranks per node, \dmodel{} transfers gradient chunks via copy engines and one-sided RDMA with 0 SMs, launching brief FP32 summation kernels only after chunks are staged or delivered.}
  \label{fig:fsdp-smfree}
\end{figure}

FSDP~\cite{rajbhandari2020zero,zhao2023pytorch,liang2025torchtitan} lowers per-GPU memory footprint by sharding parameters, gradients, and optimizer states across ranks, making it a widely adopted data-parallel strategy for large-scale model training.
To hide the layer-wise all-gather and reduce-scatter overhead, FSDP executes communication on dedicated streams, overlapping it with computation.
Yet at multi-node scale, particularly in MoE training, this native design faces two practical limitations.
First, standard SM-based collectives and communication-related packing, unpacking, and casting kernels compete directly with active computation for GPU SMs, prolonging compute kernel execution (\cref{fig:fsdp-smfree}a, left).
Second, isolated per-stream allocator pools prevent buffer reuse and cause cross-stream memory fragmentation (\cref{fig:fsdp-schedule}a, top), while delayed or unordered parameter prefetching (\cref{fig:fsdp-schedule}b, top) and single-buffer gradient reduction (\cref{fig:fsdp-rs}a) stall the compute stream.
To address both limitations, \dmodel{} combines SM-free all-gather and low-SM reduce-scatter built on RDMA and copy engines (\cref{sec:fsdp_sm_free}) with compute-stream pool sharing and overlap scheduling (\cref{sec:fsdp_elastic_overlap}) in its FSDP2 runtime.
Moreover, for MoE models, \dmodel{} decouples dense (non-expert) and routed-expert parameter sharding into independent $M{\times}L$ groups ($M$ nodes with $L$ ranks per node) without coupling non-expert sharding to the expert-parallel degree, giving rise to the mixed intra- and cross-node topologies and intra-layer subgroups addressed below.
\subsection{SM-Free and Low-SM Collective Communication}
\label{sec:fsdp_sm_free}

When all-gather and reduce-scatter overlap with layer computation, SM-based collectives and their packing, unpacking, and casting kernels contend for GPU SMs, leaving fewer SMs for active compute kernels (e.g., attention and MoE grouped GEMMs).
If the remaining SMs can no longer fit a compute kernel's thread blocks into the same number of waves, execution spills into extra tail waves (wave quantization), increasing compute latency (\cref{fig:fsdp-smfree}a, left).
To mitigate this contention, \dmodel{} implements an SM-free all-gather and a low-SM reduce-scatter that execute cross-node transfers via host-driven one-sided RDMA and intra-node transfers via hardware copy engines.
This design keeps all SMs free during data transfers and uses only a few briefly for gradient summation, allowing concurrent compute kernels to avoid contention-induced tail waves (\cref{fig:fsdp-smfree}a, right).

\paragraph{SM-Free All-Gather.}
During all-gather, \dmodel{} receives incoming shards into pre-registered communication buffers and transfers them via copy engines into full-parameter buffers.
For $M{\times}L$ groups, all-gather executes in two SM-free stages (\cref{fig:fsdp-smfree}b).
(1)~Inter-node transfer: each rank issues one-sided RDMA writes to send its local shard only to same-rail peers (those sharing the same local rank $k$) across the other $M - 1$ nodes, so the receive buffer holds $M - 1$ remote shards rather than all $ML$ group shards.
(2)~On-node placement: copy engines multicast the local shard and incoming remote shards across all $L$ local ranks (or copy them locally when $L = 1$) directly into full-parameter buffers without SM unpacking kernels.
Each remote shard triggers placement immediately upon arrival rather than waiting for all remote shards, overlapping on-node placement with ongoing inter-node transfers. 
Moreover, in mixed-precision training with FP32 master weights and BF16 computation, \dmodel{} pre-casts local FP32 parameter shards into BF16 once after each optimizer step and reuses them across forward and backward all-gathers, eliminating casting kernels from overlap windows.

\paragraph{Low-SM Reduce-Scatter.}

Unlike all-gather, reduce-scatter also requires summing gradients across ranks.
\dmodel{} still performs gradient transfers via one-sided RDMA and copy engines without using compute SMs; only once gradient chunks are staged or delivered does it launch a small kernel on a few SMs for elementwise summation, never holding SMs during network waits.
For groups spanning $M$ nodes with $L > 1$ ranks per node, reduce-scatter executes in two stages mirroring all-gather (\cref{fig:fsdp-smfree}c, bottom).
(1)~Intra-node partial reduction: each rank copies gradient chunks into double buffers via copy engines and sums them with a lightweight kernel across the $L$ local ranks over the intra-node fabric, reducing subsequent cross-node traffic by a factor of $L$.
(2)~Inter-node exchange: each rank exchanges only these node-level partial sums via one-sided RDMA across same-rail peers and accumulates the final gradient shards with a brief FP32 summation kernel.
For cross-node groups with a single rank per node ($L = 1$; \cref{fig:fsdp-smfree}c, top), intra-node reduction is unnecessary.
In this $L = 1$ case, because mixed-precision backward passes produce BF16 gradients, rather than pre-casting and packing them into a full-group FP32 buffer, each rank copies raw BF16 gradient chunks via copy engines into small double buffers and streams them via one-sided RDMA writes.
The receiver's summation kernel then reads these BF16 chunks and accumulates them directly in FP32, halving cross-node RDMA traffic while retaining full FP32 reduction precision. 
Moreover, each rank (indexed $r \in \{0, \dots, M - 1\}$ along its $M$-node rail) issues RDMA writes starting from peer $(r + 1) \bmod M$ rather than all ranks targeting the same node simultaneously, spreading writes across receiver NICs to mitigate many-to-one congestion.

\begin{figure}[!htb]
\centering
\includegraphics[width=\textwidth]{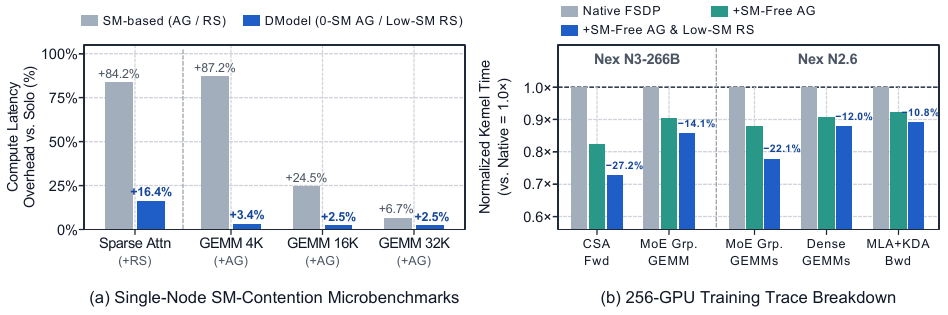}
\caption{\textbf{Evaluation of SM-free and low-SM collectives.}
(a)~Compute latency overhead relative to solo execution in single-node microbenchmarks: sparse attention co-executed with $1{\times}8$ reduce-scatter, and a BF16 projection GEMM ($K=6{,}144, N=2{,}048$) overlapped with two-GPU all-gather.
(b)~Normalized compute kernel time relative to native FSDP in 256-GPU training traces (32 eight-GPU nodes, 8K context).}
\label{fig:fsdp-offload-eval}
\end{figure}

\paragraph{Performance.}
In single-node microbenchmarks (\cref{fig:fsdp-offload-eval}a), \dmodel{}'s low-SM reduce-scatter cuts sparse-attention latency overhead for a $1{\times}8$ group from 84.2\% to 16.4\% by restricting SM usage to brief summation kernels.
Likewise, when overlapping a projection GEMM with two-GPU all-gather, SM-based all-gather inflates latency by up to 87.2\% (peaking at 4K tokens due to wave quantization on fewer-wave kernels), whereas \dmodel{}'s SM-free all-gather keeps overhead under 3.5\%.
In 256-GPU training traces (32 eight-GPU nodes, 8K context; \cref{fig:fsdp-offload-eval}b), incrementally enabling SM-free all-gather and low-SM reduce-scatter reduces core compute kernel times by 14.1--27.2\% relative to native FSDP on \nexThreeLarge{} (\nThreeLarge{}), with consistent reductions on \nexTwoSix{} (\nTwoSix{}).

\subsection{Overlap Scheduling and Unified Memory Pool}
\label{sec:fsdp_elastic_overlap}

\begin{figure}[!htb]
  \centering
  \includegraphics[width=\textwidth]{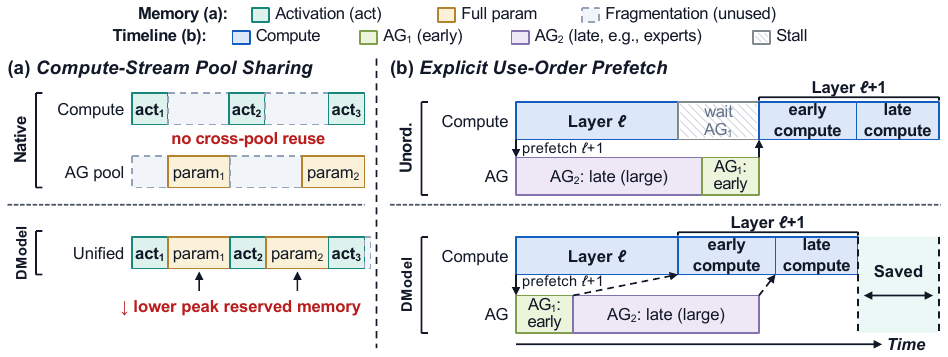}
  \caption{\textbf{Compute-stream pool sharing and explicit use-order prefetching in \dmodel{}.} 
  (a)~Memory-pool layout: isolating full-parameter buffers in a separate all-gather pool prevents cross-pool reuse with compute-stream activations and leaves fragmented unused blocks (top), whereas allocating them on the compute stream unifies the pool to reuse freed memory and lower peak reserved memory (bottom).
  (b)~Prefetch timeline: when prefetching layer $\ell{+}1$ during layer $\ell$, queuing a large late-stage all-gather ($\mathrm{AG}_2$, e.g., experts) ahead of early-stage parameters ($\mathrm{AG}_1$) stalls layer $\ell{+}1$'s early computation (top); issuing all-gathers in intra-layer use order overlaps early computation with $\mathrm{AG}_2$ to eliminate the stall (bottom).}
  \label{fig:fsdp-schedule}
\end{figure}

\paragraph{Compute-Stream Memory Pool Sharing and Explicit Prefetching.}
Complementing SM-free and low-SM collectives at the datapath level, \dmodel{} also eliminates cross-stream memory fragmentation and stream stalls in runtime scheduling.
To avoid the memory fragmentation caused by isolating transient parameter buffers in a separate stream's allocator pool (\cref{fig:fsdp-schedule}a, top), \dmodel{} allocates full-parameter buffers and performs any required local shard preparation directly on the compute stream while launching the collective asynchronously on a dedicated all-gather stream.
Sharing a unified compute-stream memory pool allows activations and transient parameters to reuse freed memory blocks, eliminating cross-pool fragmentation and lowering peak reserved memory (\cref{fig:fsdp-schedule}a, bottom).

However, because buffer allocation and shard preparation now run on the compute stream, on-demand execution queues them behind active compute kernels and delays the all-gather; moreover, intra-layer device-to-host (D2H) synchronizations can stall the host mid-layer, preventing it from running ahead to issue the next layer's all-gather early.
Accordingly, \dmodel{} configures explicit forward and backward prefetch schedules following each pass's dependency order: before executing layer $\ell$, the runtime enqueues buffer allocation, shard preparation, and asynchronous all-gather for the upcoming layer ($\ell{+}1$ in forward, $\ell{-}1$ in backward) to overlap with layer $\ell$'s computation.
When a layer contains multiple sharding subgroups sharing the all-gather stream, computation consumes smaller entry parameters before larger downstream subgroups (e.g., routed experts); queuing a heavy downstream all-gather first stalls the next layer's initial computation (\cref{fig:fsdp-schedule}b, top).
\dmodel{}'s forward prefetch schedule therefore dispatches subgroup all-gathers strictly in intra-layer use order, ensuring entry parameters are ready before the layer begins so initial computation overlaps with the heavier downstream all-gathers (\cref{fig:fsdp-schedule}b, bottom).

\begin{figure}[!htb]
\centering
\includegraphics[width=\textwidth]{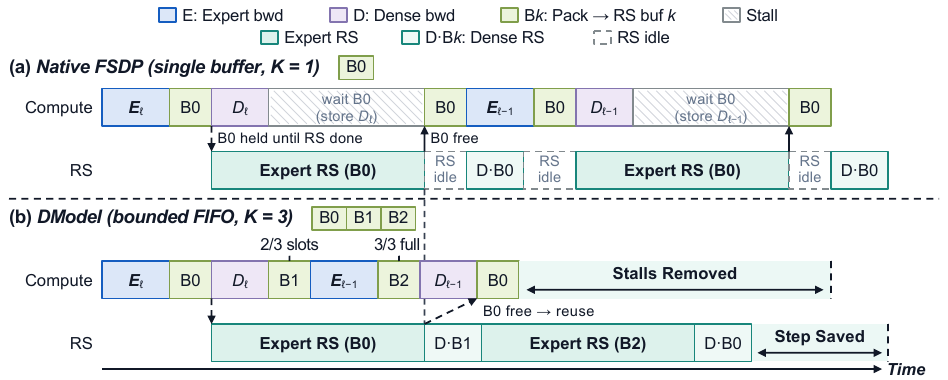}
\caption{\textbf{Backward reduce-scatter input-buffer scheduling in \dmodel{}.}
(a)~With a single shared buffer ($\mathrm{B0}$, $K=1$), a long expert reduction holds $\mathrm{B0}$ beyond the brief dense backward pass ($D_\ell$), forcing the compute stream to stall before packing dense gradients and leaving idle gaps on the reduction stream.
(b)~\dmodel{} cycles through a bounded FIFO queue ($\mathrm{B0}$--$\mathrm{B2}$, $K=3$) so subsequent groups pack gradients into free buffers while earlier reductions remain in flight, reusing $\mathrm{B0}$ once freed to eliminate stalls and keep the reduction stream continuously utilized.}
\label{fig:fsdp-rs}
\end{figure}

\paragraph{Multi-Buffered Gradient Reduction.}
During backpropagation, each sharding group stages its gradients into a contiguous input buffer allocated on the compute stream (packing and casting when required by the collective backend) before dispatching an asynchronous reduce-scatter on a separate reduction stream.
Sharing a single buffer ($K=1$) across sharding groups forces a cross-stream wait before reuse, requiring group $i$'s reduction to finish within the next group's backward pass ($T_{\mathrm{RS}}^{(i)} \le T_{\mathrm{bwd}}^{(i+1)}$; \cref{fig:fsdp-rs}a).
At multi-node scale, shortened intra-layer windows (e.g., dense backward following cross-node MoE expert reductions) and network jitter or routing skew frequently violate this bound, turning exposed reduction tails into compute-stream bubbles.
Accordingly, \dmodel{} configures a bounded FIFO queue of $K$ reduction input buffers (\cref{fig:fsdp-rs}b), waiting to reclaim the oldest buffer only when $K$ reductions are in flight and extending an in-flight reduction's hiding window to $\sum_{j=1}^{K} T_{\mathrm{bwd}}^{(i+j)}$.
In practice, a small queue depth (e.g., $K = 2$ or $3$) suffices to eliminate these buffer-reuse stalls with modest memory overhead.

\begin{table}[!htb]
\centering
\footnotesize
\captionsetup{skip=3pt}
\renewcommand{\arraystretch}{1.14}
\setlength{\aboverulesep}{2pt}
\setlength{\belowrulesep}{2pt}
\setlength{\tabcolsep}{4pt}
\caption{\textbf{End-to-end overlap scheduling evaluation on 256 GPUs (8K context).} Throughput gains are reported relative to native FSDP with all other training settings fixed; $M{\times}L$ denotes $M$ nodes with $L$ ranks per node, and Full enables pool sharing with explicit use-order prefetching and $K=3$ multi-buffered reduce-scatter.}
\label{tab:fsdp-sched-eval}
\begin{tabularx}{\linewidth}{@{}l X c c c c@{}}
\toprule
& & \multicolumn{2}{c}{\textbf{Throughput Gain}} & \multicolumn{2}{c}{\textbf{Step Time (Baseline $\rightarrow$ Full)}} \\
\cmidrule(lr){3-4} \cmidrule(lr){5-6}
\textbf{Model} & \textbf{Sharding ($M{\times}L$)} & \textbf{+Pool \& Prefetch} & \textbf{+RS FIFO ($K=3$)} & \textbf{Mean} & \textbf{Std} \\
\midrule
\nexThreeLarge{} & $1{\times}8$ non-expert, $32{\times}1$ expert & +7.4\% & \textbf{+11.3\%} & 12.91\,s $\rightarrow$ \textbf{11.58\,s} & 0.66\,s $\rightarrow$ \textbf{0.21\,s} \\
\nexTwoSix{} & $8{\times}8$ non-expert, $16{\times}1$ expert & +25.7\% & \textbf{+28.1\%} & 10.82\,s $\rightarrow$ \textbf{8.43\,s} & 0.50\,s $\rightarrow$ \textbf{0.15\,s} \\
\bottomrule
\end{tabularx}
\end{table}

\paragraph{Performance.}
\Cref{tab:fsdp-sched-eval} shows that full overlap scheduling ($K=3$) improves steady-state throughput by 11.3\% on \nThreeLarge{} and 28.1\% on \nTwoSix{} while cutting step-time standard deviation by over $3\times$, with larger gains on \nTwoSix{} where all sharding groups span multiple nodes and incur heavier stream stalls.
Compute-stream pool sharing with explicit use-order prefetching accounts for most of this gain ($+7.4\%$ on \nThreeLarge{} and $+25.7\%$ on \nTwoSix{}), and expanding the reduce-scatter FIFO to $K=3$ absorbs remaining reduction tails.
Combining overlap scheduling with the low-SM reduce-scatter in \cref{sec:fsdp_sm_free} on \nTwoSix{} delivers a further 4.6\% throughput gain ($+33.9\%$ total over native FSDP).
Across all configurations, training loss remains within 0.12\% of the baseline, confirming numerical fidelity.
\section{Context Parallelism with Dependency-Aware Communication Overlap}
\label{sec:cp}

\begin{figure*}[ht]
  \centering
  \includegraphics[width=\linewidth]{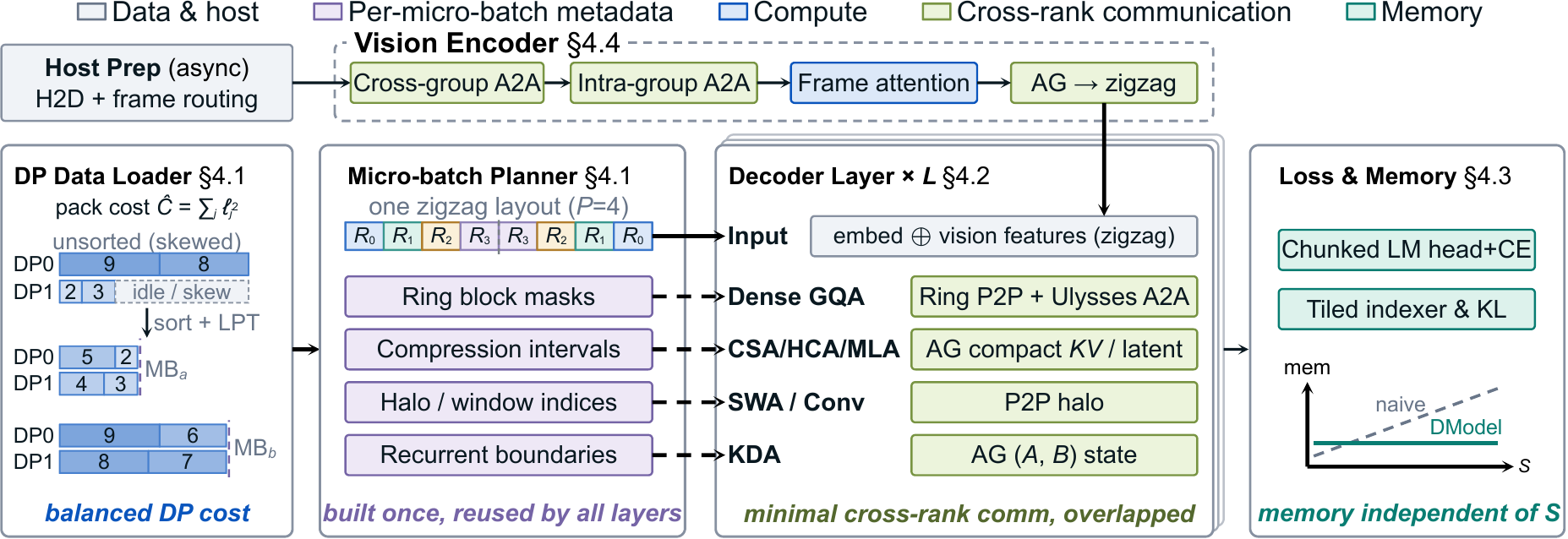}
  \caption{\textbf{Per-micro-batch lifecycle of long-context training in \dmodel.}
  Cost-balanced DP packing feeds one zigzag layout and reusable metadata across
  all $L$ layers; each operator exchanges minimal cross-rank dependencies
  (\cref{fig:cp-overlap}), vision encoding is balanced across CP groups, and
  chunked losses keep memory independent of $S$.}
  \label{fig:cp-arch}
\end{figure*}

Scaling training from 8K to 1M tokens across our model families requires supporting sequence operators with fundamentally different token dependencies. Specifically, \dmodel{} optimizes full-prefix dense grouped-query attention (GQA)~\cite{ainslie2023gqa} for \nexThreeSmall{} (\nThreeSmall{}), linear-recurrent Kimi Delta Attention (KDA)~\cite{kimilinear,glm53flash} paired with sparse multi-head latent attention (MLA)~\cite{deepseekv2,glm53} for \nexTwoSix{}, and hybrid attention combining sliding-window attention (SWA), compressed sparse attention (CSA), and heavily compressed attention (HCA)~\cite{deepseekv4} for \nexThreeLarge{}. \dmodel{} unifies these diverse operators around four design principles, summarized as a per-micro-batch lifecycle in \cref{fig:cp-arch}:
\begin{itemize}[leftmargin=*, itemsep=1.5pt, topsep=2.5pt]
\item \textbf{Unified Sharding Layout and Workload Balancing.} All layers share a single zigzag shard layout without inter-layer resharding, paired with reusable packed-document execution plans and cost-balanced DP packing (\cref{sec:cp-layout}).
\item \textbf{Dependency-Aware Minimal Communication and Overlap.} Rather than exchanging full token hidden states or uncompressed KV across ranks, each operator communicates only its minimal cross-rank dependency over the matching interconnect, launches transfers asynchronously with first-consumer synchronization, and preserves compact boundary states across activation checkpointing to avoid redundant recomputed collectives (\cref{sec:cp-deps}).
\item \textbf{Sequence-Length-Independent Intermediate Memory.} Sparse-attention indexer score tables and full-vocabulary output logits are computed in tiles or chunks online so intermediate memory does not scale with sequence length (\cref{sec:cp-memory}).
\item \textbf{Load-Balanced Multimodal Vision Encoding.} Patch redistribution within each CP group and cost-aware frame routing across CP groups eliminate vision encoding skew across high-resolution frames and mixed text-media batches (\cref{sec:cp-vision}).
\end{itemize}


\subsection{Unified Partitioning and Workload Balancing}
\label{sec:cp-layout}

In long-context training, compute imbalance turns the slowest rank into a straggler that stalls synchronous data-parallel and context-parallel training, affecting not only conventional dense attention but also sparse-attention indexers and compressed dense attention such as HCA. To eliminate intra-sequence skew, \dmodel applies a single zigzag shard layout~\cite{brandon2023striped,zhu2024ringflashattn,megatroncp} across every layer so that causal attention and sparse indexers remain balanced without resharding between layers (\cref{fig:cp-arch}, planner). A sequence of length $S$ is split into $2P$ chunks of length $c = S/(2P)$ across all $P$ CP ranks, with rank $r$ holding $\mathcal{I}(r) = [rc,\,(r{+}1)c) \cup [(2P{-}1{-}r)c,\,(2P{-}r)c)$. Pairing an early and a late chunk equalizes causal FLOPs while keeping each rank's tokens in two contiguous runs whose boundaries are tracked directly by windowed and recurrent operators. On packed documents, \dmodel computes intersections between documents and chunks once per micro-batch and derives shared execution plans (ring block masks, compression intervals, and recurrent boundary segments) reused by all layers.

Across DP replicas, packs with identical token counts still exhibit large quadratic attention skew. The dataloader therefore estimates each pack's cost as $\widehat{C} = \sum_j \ell_j^2$ over document lengths $\ell_j$~\cite{cai2026nosecondrun} and sorts packs within a small window to preserve the data mixture. It then groups packs of similar cost into global micro-batches, while balancing ranks that hold multiple packs via longest-processing-time-first (LPT) scheduling~\cite{graham1969bounds} (\cref{fig:cp-arch}, data loader; see also~\cite{wang2025wlbllm,ge2025bytescale}).
\subsection{Dependency-Aware Communication Overlap}
\label{sec:cp-deps}

\begin{figure*}[ht]
\centering
\includegraphics[width=\linewidth]{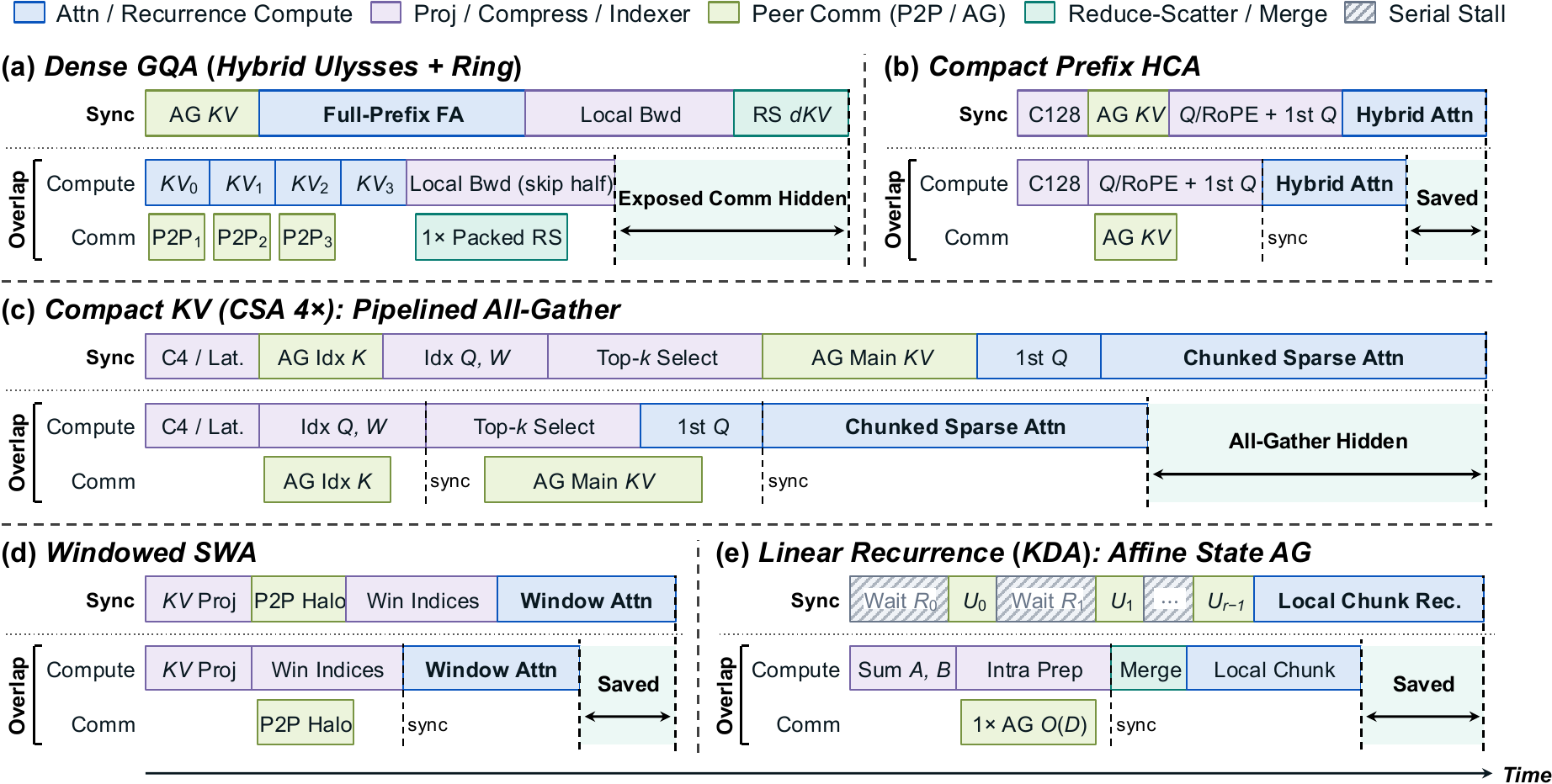}
\caption{\textbf{Dependency-aware communication overlap across sequence operators.}
Each panel compares a single-row synchronous baseline (\emph{Sync}) against
\dmodel's overlapped schedule (\emph{Overlap}) on an identical compute workload,
hiding minimal transfers behind local compute and synchronizing at the first
consumer (dashed \emph{sync}): (a)~ring GQA (\nThreeSmall),
(b)~HCA (\nThreeLarge), (c)~CSA ($4\times$, \nThreeLarge),
(d)~SWA halo (\nThreeLarge), and (e)~KDA (\nTwoSix) replacing serial state passing
($U_0, U_1, \dots$) with an affine all-gather.}
\label{fig:cp-overlap}
\end{figure*}

Under the unified zigzag layout, \dmodel matches each operator's collective to its token dependency and hides transfers behind local compute, synchronizing only at the first consumer (\cref{fig:cp-overlap}).

For \textbf{dense GQA} in \nThreeSmall, full-prefix attention requires $O(S\,d_{\text{kv}})$ KV communication, so \dmodel pairs intra-node Ulysses head parallelism~\cite{jacobs2023ulysses} ($P_{\text{ulysses}}$ up to the KV head count) with inter-node ring KV prefetching~\cite{liu2024ringattention,fang2024usp,gu2024loongtrain} ($P_{\text{ring}} = P / P_{\text{ulysses}}$). Each ring transfer overlaps with variable-length local attention~\cite{dao2022flashattention} and FP32 log-sum-exp merging~\cite{milakov2018online}, while zigzag sharding skips the masked half of off-diagonal blocks and backward returns peer KV gradients in one packed reduce-scatter (\cref{fig:cp-overlap}a).

For \textbf{windowed operators} (such as SWA with window $w$ in \nThreeLarge), each token depends only on the preceding $w{-}1$ tokens, keeping per-rank traffic $O(w\,d_{\text{kv}})$ and independent of $S$. Each zigzag run fetches its $(w{-}1)$-token boundary halo from one neighbor via point-to-point transfers (reversed in backward); for $w \ll S$, this constant-size halo overlaps cleanly with window index generation (\cref{fig:cp-overlap}d).

For \textbf{compact KV operators}, local compression or latent projection shrinks prefix communication before cross-rank transfers begin. Specifically, HCA ($m=128$) and CSA ($m=4$) in \nThreeLarge reduce per-rank KV volume from $O(S\,d_{\text{kv}})$ to $O(S\,d_{\text{kv}}/m)$ (plus compressed indexer keys for CSA), while sparse MLA in \nTwoSix projects keys and values into a latent dimension $d_c \ll H d_h$ across $H$ heads of dimension $d_h$, lowering traffic to $O(S\,d_c)$ instead of exchanging $O(S d)$ raw hidden states of model dimension $d$. Because compression and latent projection depend only on local tokens, every all-gather launches before queries are ready. CSA overlaps its compressor halo with query latent projection and pipelines two gathers behind indexer projections, top-$k$ selection, and the first query chunk, whereas HCA and sparse MLA hide their single gather behind query projection, rotary position embeddings (RoPE), and the first query chunk (\cref{fig:cp-overlap}b--c).

For \textbf{linear recurrent layers} such as KDA in \nTwoSix, which maintain a $d_k \times d_v$ state per head, delta rule updates are affine, allowing \dmodel to replace sequential cross-rank state passing with a single all-gather per direction. Each rank locally summarizes its cross-rank document runs as $\mathbf{U}_{\text{out}} = \mathbf{U}_{\text{in}} \mathbf{A} + \mathbf{B}$~\cite{yang2024deltanet}, keeping communication at $O(D\,H d_k d_v)$ across $H$ heads for $D$ cross-rank documents independent of $S$. The gathered transitions are then composed chronologically in a fused kernel to compute each rank's incoming state before launching local chunked recurrence. Under activation checkpointing, \dmodel selectively saves these compact, length-independent boundary states~\cite{korthikanti2023reducing} so backward recomputation skips the collective entirely (\cref{fig:cp-overlap}e).

\subsection{Chunked Intermediate Computation for Million-Token Contexts}
\label{sec:cp-memory}

Even after CP partitions token activations across ranks, large intermediate tensors whose size scales with sequence length $S$ can still exceed device memory at million-token contexts, primarily sparse-attention indexer score tables and full-vocabulary output logits. \dmodel avoids full materialization via tiled and chunked online computation, keeping peak memory independent of $S$.

\paragraph{Tiled indexer scoring and distillation loss.}
For a 1M-token sequence at $\mathrm{CP}=32$, materializing FP32 scores between $S_{\text{loc}}=32\text{K}$ local queries and $N_c=256\text{K}$ compressed keys requires 32\,GiB per rank after head reduction (and 2\,TiB across 64 indexer heads prior to reduction). Rather than constructing the full score matrix, \dmodel tiles queries within a fixed workspace size and performs head reduction, document-boundary masking, and top-$k$ key selection online per tile. The accompanying indexer KL divergence loss follows the same chunked design: dense KL computes and recomputes loss terms chunk by chunk across forward and backward passes, while sparse KL retains gradients only for the top-$k$ selected keys, keeping peak memory independent of $S$.

\paragraph{Chunked output projection and cross-entropy.}
Similarly, materializing full BF16 vocabulary logits over a 128K vocabulary at 1M tokens consumes 256\,GiB globally (8\,GiB per rank at $\mathrm{CP}=32$). \dmodel fuses the language-modeling (LM) head projection and cross-entropy loss over sequence chunks, releasing each chunk's logits immediately after forward loss accumulation and recomputing them chunk by chunk during backward, with gradients normalized by the global CP token count~\cite{wijmans2025cce,hsu2024liger}.

\subsection{Load-Balanced Vision Encoding}
\label{sec:cp-vision}

Vision encoders execute bidirectional attention within each frame: for an input of $t$ frames with $h \times w$ spatial patches per frame ($N = t \cdot h \cdot w$ total patches), linear projection cost scales with $N$ while intra-frame attention scales with $N \cdot hw$. This super-linear scaling creates compute skew both within a CP group on high-resolution frames and across CP groups between media-heavy and text-only packs.

\paragraph{Intra-CP-group vision sharding.}
Within each CP group, \dmodel applies CP directly to the Vision Transformer (ViT) encoder to guarantee fully balanced computation across all CP ranks, ensuring that no individual rank becomes a slow straggler. Specifically, an all-to-all collective redistributes visual patches into equal shards aligned to the spatial merge factor $s^2$ (e.g., $2{\times}2$) while tracking global frame boundaries for 2D RoPE, equalizing projection and MLP workload across ranks. Each vision block then applies Ulysses-style sequence-to-head and head-to-sequence all-to-alls so every rank computes the same full intra-frame bidirectional attention over $H_{\text{vis}}/P$ vision heads, achieving strict attention balance as well. After spatial merging reduces the visual token count by $s^2\times$, a final all-gather (reduce-scatter in backward) maps the merged visual features back onto the language decoder's zigzag layout.

\paragraph{Cross-CP-group frame routing.}
Across CP groups, \dmodel eliminates media-versus-text imbalance by precomputing a cost-aware frame routing plan over each gradient accumulation window; when intra-group vision sharding is enabled, routing operates at CP-group granularity to preserve intra-group locality. An all-to-all collective dispatches input pixels from media-heavy groups to available executor groups, including otherwise idle text-only groups, for balanced vision encoding. Once encoding and spatial merging complete, a differentiable all-to-all returns the $s^2\times$ smaller merged features to their originating ranks for language decoding.

\section{Pipelined Expert Parallelism with Dynamic Expert Replication}
\label{sec:ep}

EP partitions routed experts across ranks and introduces two all-to-all exchanges per MoE layer.
\dmodel hides these transfers through chunked pipelining with shared-expert overlap as well as tile-pipelined unified megakernel execution (\cref{sec:ep-overlap}), while dynamic expert replication absorbs per-micro-batch routing skew (\cref{sec:ep-balance}).

\subsection{Overlapping Communication with Expert Computation}
\label{sec:ep-overlap}

\begin{figure}[!htb]
\centering
\includegraphics[width=\linewidth]{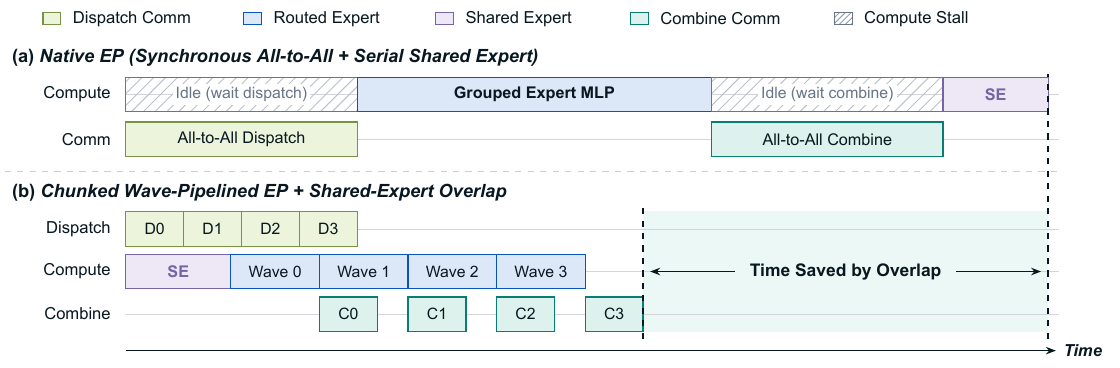}
\caption{\textbf{Compute-communication overlap in EP.} (a)~Native EP serializes synchronous all-to-all dispatch, grouped expert MLPs, combine, and shared-expert compute. (b)~Chunked wave-pipelined EP overlaps peer transfers with grouped MLP waves and schedules shared-expert compute alongside the first dispatch wave to hide the leading communication wave.}
\label{fig:ep-overlap}
\end{figure}

\paragraph{Chunked Pipelining and Shared-Expert Overlap.}
Native EP runs blocking all-to-all dispatch, grouped expert MLPs, blocking all-to-all combine, and shared-expert computation sequentially (\cref{fig:ep-overlap}a).
To overlap communication with routed-expert compute across general EP topologies, \dmodel splits each rank's routed tokens into multiple balanced waves (\cref{fig:ep-overlap}b).
Asynchronous peer copies transfer incoming waves while the GPU executes grouped GEMMs on the active wave and returns completed outputs from earlier waves, leaving only the first dispatch wave and the last combine wave exposed.
When shared experts are present, \dmodel schedules their computation concurrently with the first dispatch wave to hide the start of the pipeline.

\paragraph{Tile-Level Pipelining via MegaMoE.}
Beyond wave-level chunked pipelining, \dmodel integrates the MegaMoE unified megakernel execution engine to push communication-computation overlap down to tile granularity.
In the forward pass, MegaMoE fuses token dispatch, expert computation, and output combine into a single persistent kernel; in the backward pass, it overlaps peer gradient transfers with local weight-gradient computation.

\subsection{Load Balancing through Expert Replication}
\label{sec:ep-balance}

\begin{figure}[!htb]
\centering
\includegraphics[width=0.9\linewidth]{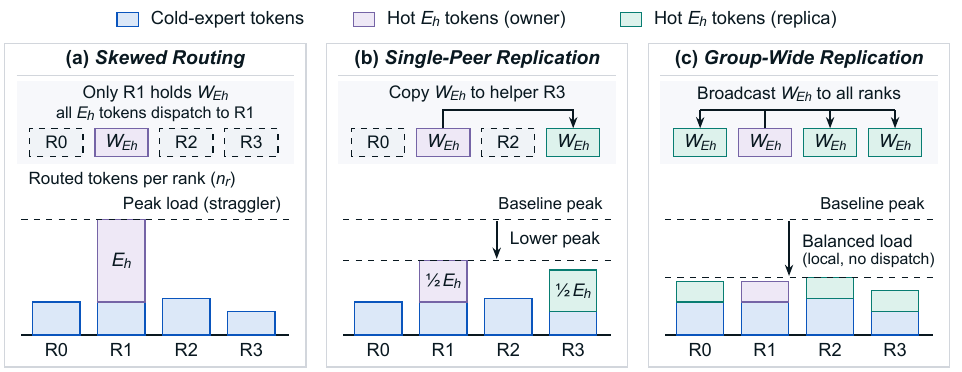}
\caption{\textbf{Replication-based dynamic expert balancing.} (a)~Skewed routing concentrates tokens on hot expert $E_h$ on rank R1, creating a straggler. (b)~Single-peer replication copies $W_{E_h}$ to a lightly loaded helper rank to split localized peaks. (c)~Group-wide replication broadcasts $W_{E_h}$ across the EP group so every rank computes its hot tokens locally with no token dispatch.}
\label{fig:ep-balance}
\end{figure}

Auxiliary load-balancing losses smooth average expert utilization across training steps, yet dynamic token dispatching still produces sharp per-micro-batch imbalance.
This skew is particularly severe in vision-language training, where spatially redundant visual tokens across all EP ranks route simultaneously to a few specialized experts.
When hot experts reside on one rank $r$ (\cref{fig:ep-balance}a), its routed token count $n_r$ rises well above the per-rank mean.
Each rank stores intermediate expert activations and dispatch staging buffers in proportion to $n_r$, so hot-expert skew increases both layer step time and peak per-rank memory, risking out-of-memory failures on rank $r$.

\dmodel resolves per-micro-batch hotspots by replicating hot expert weights at runtime (cf.~\cite{he2022fastermoe}).
Based on per-micro-batch routing counts, the planner selects either single-peer replication, copying the weights $W_{E_h}$ of a hot expert $E_h$ to an underloaded helper rank to split its incoming tokens (\cref{fig:ep-balance}b), or group-wide replication, broadcasting $W_{E_h}$ across the EP group so every rank computes its hot tokens locally without token dispatch (\cref{fig:ep-balance}c).
Replication triggers only for the few hottest experts when the load imbalance outweighs the cost of replicating their weights, reducing both straggler step time and peak per-rank activation memory.


\begin{table}[htbp]
\captionsetup{skip=3pt}
\caption{\textbf{End-to-end and MoE-region improvements of \dmodel's pipelined EP over native EP.} All metrics are reported relative to native EP. Trace metrics span the full MoE block (routing, dispatch, experts, and combine) on the main compute stream, with backward including activation-checkpoint recomputation.}
\label{tab:ep-eval}
\centering\small
\renewcommand{\arraystretch}{1.05}
\setlength{\aboverulesep}{0.25ex}
\setlength{\belowrulesep}{0.35ex}
\setlength{\tabcolsep}{3pt}
\begin{tabularx}{\linewidth}{@{}l X r r r r@{}}
\toprule
\textbf{Model} & \textbf{Setup} & \textbf{Throughput} & \textbf{MoE Total} & \textbf{MoE Fwd / Bwd} & \textbf{Exposed Stalls} \\
\midrule
\nexTwoSix & 128 GPUs, 256K, $\mathrm{CP}=8, \mathrm{EP}=8$ & \textbf{+14.0\%} & \textbf{$-$30.2\%} & $-$40.2\% / $-$25.1\% & \textbf{$-$82.3\%} \\
\nexThreeLarge & 256 GPUs, 8K, $\mathrm{CP}=1, \mathrm{EP}=8$ & \textbf{+9.7\%} & \textbf{$-$15.9\%} & $-$9.2\% / $-$18.1\% & \textbf{$-$40.7\%} \\
\bottomrule
\end{tabularx}
\end{table}

We evaluate \dmodel's pipelined EP against native EP on \nexTwoSix (128 GPUs, 256K context, $\mathrm{CP}=8, \mathrm{EP}=8$) and \nexThreeLarge (256 GPUs, 8K context, $\mathrm{CP}=1, \mathrm{EP}=8$) (\cref{tab:ep-eval}).
\dmodel improves end-to-end throughput by 14.0\% on \nexTwoSix (12.3\% step-time reduction) and 9.7\% on \nexThreeLarge (8.8\% step-time reduction).
Execution traces confirm that these gains stem directly from hiding MoE communication on the main compute stream: \dmodel cuts exposed MoE compute-stream stalls by 82.3\% on \nexTwoSix and 40.7\% on \nexThreeLarge, reducing total MoE-region duration by 30.2\% (40.2\% in forward and 25.1\% in backward including recomputation) and 15.9\% (9.2\% in forward and 18.1\% in backward including recomputation), respectively.
\section{Offloading and Selective Recomputation for Memory-Efficient Training}
\label{sec:memory}

\subsection{Contention-Aware Offloading}
\label{sec:memory-fast-offloading}

Training tensors often occupy GPU memory well before the next computation needs them. Parameter shards and saved activations can sit idle for several layers, and gradients and optimizer state can remain idle until the optimizer step. Offloading these tensors to host memory during these intervals frees GPU memory~\cite{rhu2016vdnn,ren2021zerooffload}. Two costs can limit training throughput when offloading is enabled. Host--device copies can compete with inter-node communication for PCIe bandwidth and delay dependent computation. Running the optimizer on the CPU can also leave the GPU waiting for updated parameters. We address these costs with a scheme we call Contention-Aware Offloading. It has two components: Flex Comm and a streaming optimizer. Flex Comm schedules host--device transfers around inter-node traffic. As the GPU computes updates for one parameter group, the streaming optimizer prefetches the optimizer state and gradients for later groups. CPU workers apply the completed updates to the master parameters.

\begin{figure*}[ht]
  \centering
  \includegraphics[width=0.80\linewidth]{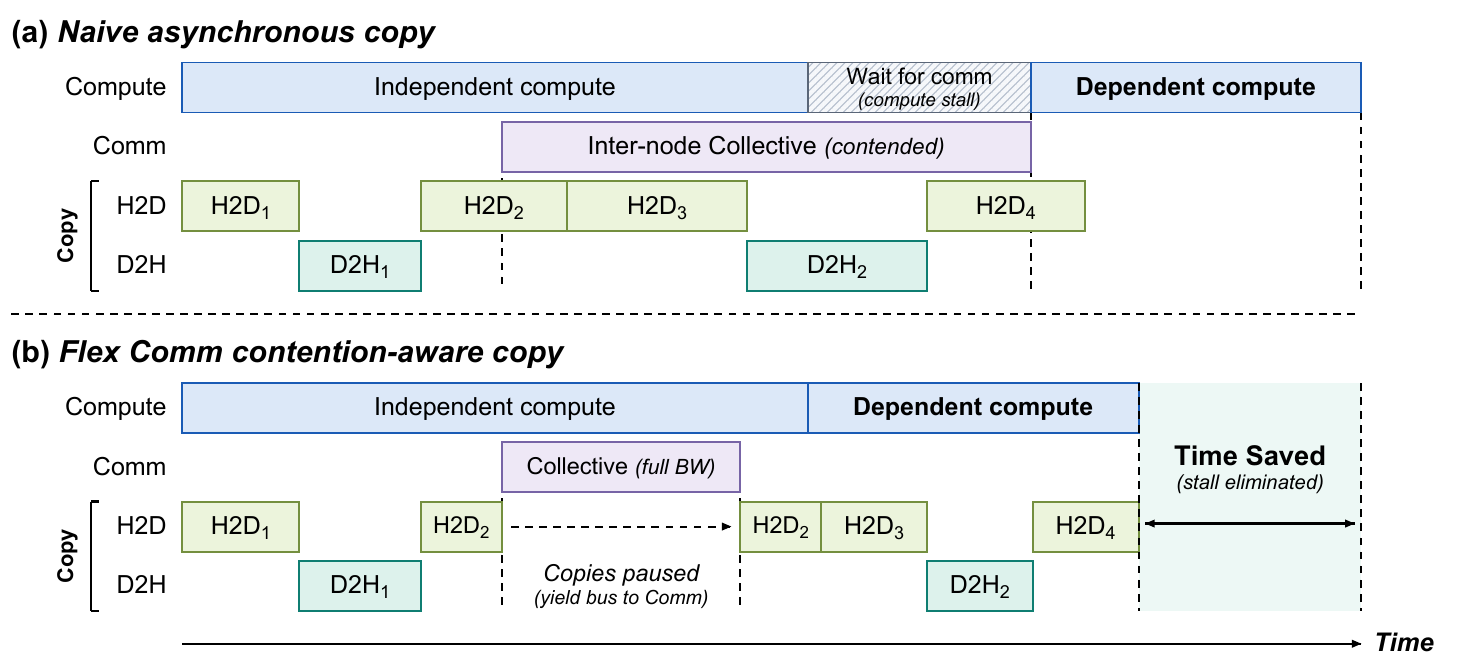}
  \caption{Host--device copies and inter-node communication on a shared PCIe link. (a)~Naive asynchronous copies contend with the collective and delay dependent computation. (b)~Flex Comm pauses the submission of new copy chunks during heavy inter-node traffic. The collective finishes before independent computation ends. Flex Comm then resumes the host-to-device (H2D) transfer H2D$_2$.}
  \label{fig:flex-comm-overlap}
\end{figure*}

\paragraph{Flex Comm.}
Host--device copies and inter-node collectives can share a PCIe link. Copies on a busy link can slow a collective and delay the computation that needs its result. Flex Comm uses network byte counters to decide at runtime when to issue new chunks of a host--device copy. This avoids the need to design a copy schedule in advance for each model and parallel layout. The schedule adapts directly to changes in traffic as the workload varies. The framework submits the copy when its tensor dependencies are met. Flex Comm limits the number of bytes in flight, pauses new chunks when the counters indicate heavy inter-node traffic, and resumes transfers as traffic subsides (\cref{fig:flex-comm-overlap}). Urgent prefetches take priority over background writes. The same scheduling policy applies across models and parallel layouts without hooks around individual collectives.

\paragraph{Streaming Optimizer.}
We wrap AdamW~\cite{loshchilov2017decoupled} and Muon~\cite{jordan2024muon} in a common interface so that optimizer computation can overlap with host--device transfers. Each wrapper groups the gradients and optimizer state needed for an update, specifies the order in which the optimizer consumes these groups, and submits completed updates for writeback. The runtime prefetches the groups in consumption order. Once a group is ready, the GPU can compute its update as the runtime loads later groups. Each optimizer sets its own input granularity. AdamW can operate on individual parameter elements. Muon typically needs the gradient and optimizer state for a complete parameter matrix.

Prefetch starts at a configured layer during backward. At this point, the runtime loads only the inputs for the earliest updates to limit peak GPU memory use. Gradients needed by these updates can stay on the GPU from the time they are produced, avoiding a round trip through host memory. When backward ends, the runtime starts loading the remaining inputs.

\begin{figure*}[ht]
  \centering
  \includegraphics[width=0.81\linewidth]{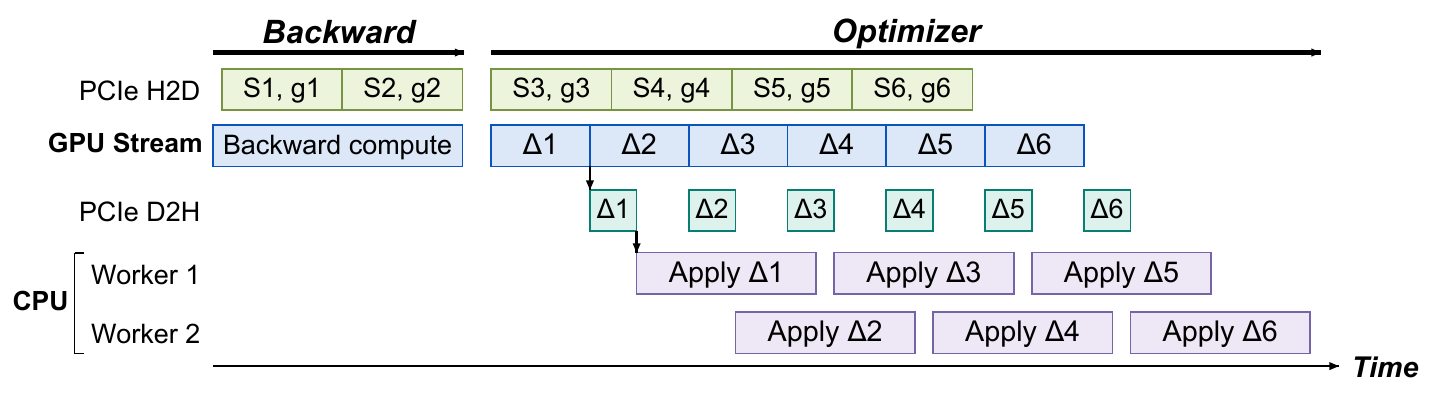}
  \caption{Streaming optimizer timeline for six input groups in consumption order. For group $i$, $S_i$ is optimizer state, $g_i$ is the gradient, and $\Delta_i$ is the parameter update. The first two groups are prefetched during backward. Subsequent input transfers overlap GPU updates and the return of completed updates to the CPU workers.}
  \label{fig:streaming-optimizer-overlap}
\end{figure*}

The GPU computes parameter updates, and CPU workers apply them to the master parameter shards in host memory. This avoids copying the master parameters to the GPU for the optimizer step and copying them back afterward. In \cref{fig:streaming-optimizer-overlap}, the GPU computes $\Delta_2$. This computation overlaps both the prefetch of optimizer state $S_4$ and gradient $g_4$ and the transfer of the previous update $\Delta_1$ back to the host. Each weight shard becomes available for the next forward prefetch as soon as its CPU update finishes.

\paragraph{Memory and throughput.}
We evaluate Contention-Aware Offloading on \nexThreeLarge using 256 GPUs (\cref{tab:memory-offloading-batch}). We report mean per-GPU throughput (TGS, tokens/s/GPU) and model FLOPs utilization (MFU; Section~\ref{sec:eval-setup}) over 80 steady-state training steps, and peak allocated GPU memory over the full run. At a fixed global batch size, offloading reduces peak allocated GPU memory by 30.2\% for 8K-token sequences ($\mathrm{CP}=1$) and by 36.2\% for 256K-token sequences ($\mathrm{CP}=8$). Throughput reaches 97.8\% and 99.5\% of the corresponding no-offload baselines, respectively.

We use the freed memory to double the global batch size at each sequence length. Both no-offload baselines run out of memory on the first step at the larger batch sizes, and both runs with offloading complete all steps successfully. Compared with the no-offload baseline at the original batch size, offloading with the doubled batch increases throughput by 7.6\% for 8K-token sequences. For 256K-token sequences, throughput increases by 14.8\%.

\begin{table}[htbp]
  \captionsetup{skip=3pt}
  \caption{Memory use and training throughput on \nexThreeLarge with 256 GPUs. Batch is the global number of sequences per step. TGS denotes throughput in tokens/s/GPU, MFU denotes model FLOPs utilization (\%), and Peak alloc. denotes peak allocated GPU memory (GiB).}
  \label{tab:memory-offloading-batch}
  \centering\small
  \renewcommand{\arraystretch}{1.05}
  \setlength{\aboverulesep}{0.25ex}
  \setlength{\belowrulesep}{0.35ex}
  \begin{tabularx}{\linewidth}{@{}l l r *{3}{>{\centering\arraybackslash}X}@{}}
    \toprule
    \textbf{Sequence length / CP} & \textbf{Offload} & \textbf{Batch} & \textbf{TGS} & \textbf{MFU} & \textbf{Peak alloc. (GiB)} \\
    \midrule
    \multicolumn{6}{@{}l}{(a) Fixed batch size} \\
    8K / $\mathrm{CP}=1$   & Off & 1,024 & \textbf{2,968} & \textbf{25.5\%} & 104.3 \\
                & On  & 1,024 & 2,903 & 25.0\% & \textbf{72.8} \\
    256K / $\mathrm{CP}=8$ & Off & 32    & \textbf{2,566} & \textbf{22.6\%} & 106.2 \\
                & On  & 32    & 2,553 & 22.5\% & \textbf{67.7} \\
    \midrule
    \multicolumn{6}{@{}l}{(b) Doubled batch size} \\
    8K / $\mathrm{CP}=1$   & Off & 2,048 & \multicolumn{3}{c}{Out of Memory} \\
                & On  & 2,048 & \textbf{3,194} & \textbf{27.5\%} & 97.2 \\
    256K / $\mathrm{CP}=8$ & Off & 64    & \multicolumn{3}{c}{Out of Memory} \\
                & On  & 64    & \textbf{2,946} & \textbf{25.9\%} & 84.1 \\
    \bottomrule
  \end{tabularx}
\end{table}

\subsection{Flexible Selective Activation Checkpointing}
\label{sec:memory-sac}

\begin{figure*}[ht]
  \centering
  \includegraphics[width=\linewidth]{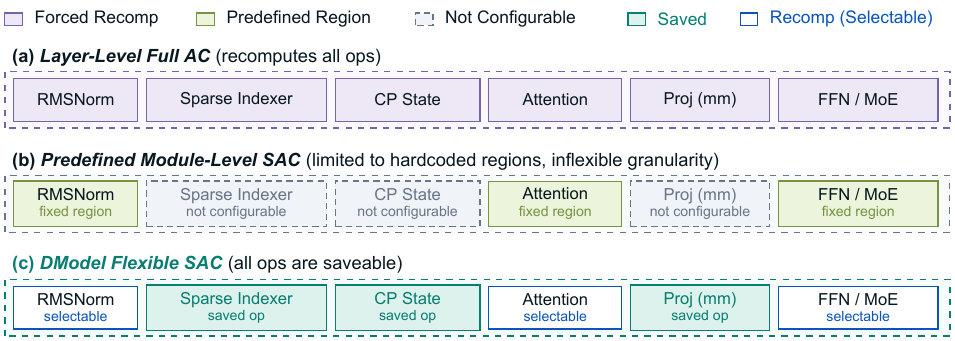}
  \caption{\textbf{Comparison of activation checkpointing granularities.} (a)~Layer-level full AC recomputes the entire Transformer block. (b)~Predefined module-level SAC hardcodes checkpoints into fixed submodule regions, requiring invasive model edits for new operators. (c)~\dmodel's flexible SAC integrates with the backend dispatcher and natively supports PyTorch operators, making every operator selectable without coupling to kernel backends.}
  \label{fig:sac-architecture}
\end{figure*}

Activation memory grows rapidly in large-scale and long-context training.
Standard layer-level activation checkpointing (AC)~\cite{chen2016sublinear} drops all intermediate activations inside each Transformer block and recomputes the entire layer during backward (\cref{fig:sac-architecture}a).
Existing selective checkpointing schemes remain rigid when scaling to modern hybrid models.
Megatron-style selective recomputation~\cite{korthikanti2023reducing} hardcodes checkpoint boundaries around predefined submodules in the model definition (\cref{fig:sac-architecture}b); introducing custom composite operators in new architectures therefore requires modifying the model implementation.
Meanwhile, PyTorch's built-in operator selective activation checkpointing (SAC) matches only dispatched PyTorch op overloads, so unregistered custom autograd kernels and composite multi-operator functions cannot be checkpointed as single units.

\dmodel designs SAC as a unified, backend-agnostic policy layer over a default full-layer checkpoint wrapper, integrating directly with the backend dispatcher while natively supporting PyTorch operators (\cref{fig:sac-architecture}c).
Users declare which logical operators to save in configuration, while unlisted operations recompute by default.

\section{Resilient Training and Fast Recovery}
\label{sec:recovery}

\begin{figure}[ht]
  \centering
  \includegraphics[width=\linewidth]{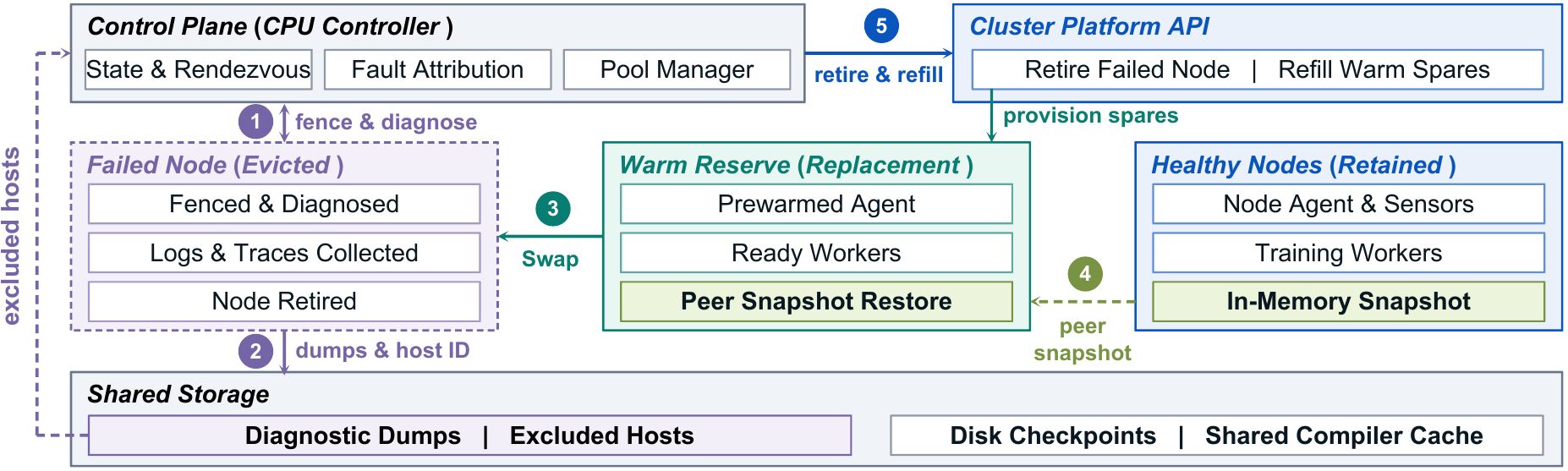}
  \caption{\textbf{Closed-loop fault recovery architecture.}
  Numbered steps show fault isolation, diagnostic capture, in-place swap,
  peer snapshot restore, and spare replenishment.}
  \label{fig:recovery-arch}
\end{figure}

\dmodel's fault recovery achieves near-zero steady-state overhead, targeted fault isolation without healthy-node churn, and fast in-place recovery around a fixed logical topology (\cref{fig:recovery-arch}). Off the step path, a decoupled control plane pairs a CPU \emph{Controller} (atomically persisted state machine, rendezvous store, and cluster API) with persistent per-node \emph{Agents} that supervise workers, manage snapshot memory, and exchange leases and step progress over lock-free shared memory.


\subsection{Asynchronous State Persistence}
\label{sec:rec-snapshot}

\begin{figure}[ht]
  \centering
  \includegraphics[width=\linewidth]{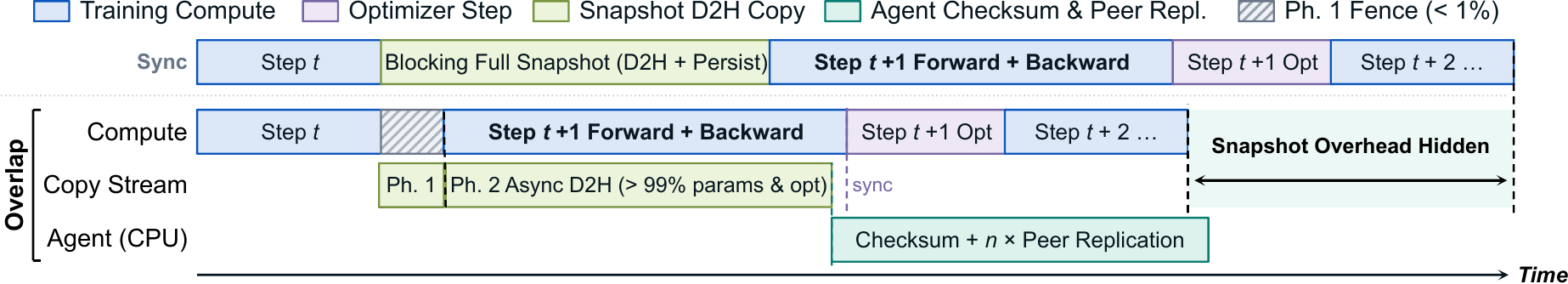}
  \caption{\textbf{Two-phase in-memory snapshotting.}
  Unlike a blocking baseline (\emph{Sync}), \dmodel fences only Phase~1
  ($<1\%$), overlaps Phase~2 D2H ($>99\%$) with forward/backward,
  and offloads $n\times$ peer replication to the CPU Agent.}
  \label{fig:recovery-overlap}
\end{figure}

\dmodel pairs frequent host-memory snapshots~\cite{wang2023gemini} with periodic PyTorch Distributed Checkpoint (DCP) disk checkpoints~\cite{pytorchdcp} as fallback. At initialization, a state registry flattens and deduplicates full training state once and splits tensors by earliest write time into two phases (\cref{fig:recovery-overlap}): phase~1 briefly fences forward-mutated buffers, while phase~2 overlaps asynchronous parameter and optimizer D2H transfers on a copy stream with the next forward and backward passes, synchronizing before the next optimizer step. Snapshots reside in Agent-owned host memory under a fixed rotating memory limit so they survive worker crashes, and Agents asynchronously checksum and replicate shards across $n$ physical nodes for peer restore.


\subsection{Fault Detection and Attribution}
\label{sec:rec-detect}

Isolated background processes monitor GPU health, NIC counters, kernel logs, and shared storage without perturbing throughput; on a stall or failure, Agents trigger parallel collective flight recorder dumps~\cite{flightrecorder} and stack traces across all ranks to shared storage before retiring nodes. From these signals, the Controller routes each failure to the narrowest action across four cases: \textbf{direct hardware or local disk faults} (GPU, NIC, or disk errors) quarantine the host onto a shared exclusion list; \textbf{ambiguous collective or phase timeouts} trigger a 60\,s diagnostic collective probe with probe-only transport logging to localize faulty links; \textbf{shared storage outages} pause training outside the restart quota while keeping nodes allocated; and \textbf{deterministic software errors} are fingerprinted and halted cleanly after a repeat limit.

\subsection{In-Place Replacement and Fast Resume}
\label{sec:rec-replace}

A pool manager maintains warm spares via the cluster platform API, retiring failed hosts, batch-refilling below a low watermark, and excluding known bad hosts (\cref{fig:recovery-arch}). Standby Agents prewarm Python, device runtimes, and intra-node communicators, validated by a brief startup check. On restore, healthy nodes reload local host-memory shards while replacement nodes fetch from surviving peers, falling back to disk only on missing or corrupted shards. Finally, a crash-safe, file-locked compiler cache on shared storage retains compiled graphs and JIT kernels across restarts, reducing compilation overhead during restarts.

\subsection{End-to-End Resilience Evaluation}
\label{sec:rec-eval}

\begin{table}[htbp]
\captionsetup{skip=3pt}
\caption{\textbf{Resilience evaluation on \nexThreeLarge (256$+$16 GPUs, 8K context).} Per-checkpoint overhead ($\Delta T$/ckpt), multi-fault recovery paths, and single-node fail-stop ablations.}
\label{tab:recovery-eval}
\centering\small
\renewcommand{\arraystretch}{1.05}
\setlength{\aboverulesep}{0.25ex}
\setlength{\belowrulesep}{0.35ex}
\setlength{\tabcolsep}{4.5pt}
\begin{tabularx}{\linewidth}{@{}l X r r@{}}
\toprule
\textbf{Checkpoint Method} & \textbf{Persistence Mode} & \textbf{Exposed} & \textbf{Total Commit} \\
\midrule
\textbf{Async Snapshot (\dmodel)} & Async D2H + peer replication & \textbf{+5.1\,s} & 55.6\,s \\
Disk DCP & Direct shared-storage write & +45.6\,s & 45.6\,s \\
Sync Snapshot & Blocking D2H + persist & +59.1\,s & 59.1\,s \\
Snapshot + Disk DCP & Blocking snapshot + disk write & +110.4\,s & 110.4\,s \\
\midrule
\textbf{Fault / Ablation Setting} & \textbf{Recovery Path} & \textbf{Fencing $\to$ Running} & \textbf{To 1st Step} \\
\midrule
\multicolumn{4}{@{}l@{}}{\textit{Multi-fault recovery path}} \\
Timeouts (Phase / Collective) & In-place restart & 106 / 110\,s & 230 / 223\,s \\
Host Faults (ENOSPC / Node / EIO) & Node swap + spare refill & 120 / 123 / 126\,s & 280 / 268 / 271\,s \\
NIC Fault (\dmodel) & Post-fence probe + node swap & 198\,s & 330\,s \\
\midrule
\multicolumn{4}{@{}l@{}}{\textit{Controlled single-node fail-stop ablations}} \\
\textbf{Full Stack (\dmodel)} & Warm spares + snapshot + cache & \textbf{123\,s} & \textbf{256\,s} \\
$-$ Peer Snapshot (Disk DCP) & Warm spares + DCP restore + cache & 195\,s & 322\,s (+66\,s) \\
$-$ Warm Pool / Prewarm & Cold start + snapshot + cache & 246\,s & 377\,s (+121\,s) \\
$-$ Shared Compile Cache & Warm spares + snapshot & 154\,s & 715\,s (+459\,s) \\
\bottomrule
\end{tabularx}
\end{table}

On \nexThreeLarge (256$+$16 GPUs, \cref{tab:recovery-eval}), async snapshotting hides 91\% of its 55.6\,s commit ($+3.2$\,s exposed, and $+1.9$\,s overhead of subsequent training steps, $8.9\times$ less than DCP). Across five consecutive faults, \dmodel recovers in place or swaps hosts within $\sim$2\,min ($\le$280\,s to 1st step) with exact loss continuity, and probing resolves an ambiguous NIC fault on the first try where blind restarts stall after 4 loops. Single-node fail-stop ablations confirm each gain: peer snapshot reduces time to worker readiness by 37\% and time to the first training step by 20.5\% compared with DCP, prewarmed spares save 121\,s cold start time of the replacement pod, and compiler caching avoids a 428\,s compilation slowdown.

\section{Agent-Assisted Development and Validation}
\label{sec:ai-for-infra}

Separating model definitions, distributed parallelization, and operator execution through the backend dispatcher (\cref{sec:overview-dispatcher}) is central to \dmodel as an AI-native training system for coding agents.
With operators isolated behind this dispatcher, we run a single-replica mini-model with reduced layer depth while preserving layer width, local micro-batch size, and within-replica parallelism so each rank sees the same per-rank input shapes as in full-scale training.

\paragraph{Sampling representative workloads with virtual DP.}
In packed long-context training, the compute load of a layer depends on the document-length distribution within each batch.
Virtual DP simulates the logical DP degree of full-scale training on a small device allocation using the production random seed and data cursor, giving the small-scale run access to a much larger pool of real training samples.
Combined with length-aware packing (\cref{sec:cp-layout}), the sampler groups these samples by document-length cost into representative packs spanning both typical batches and long-document tails.
This keeps offline kernel optimization grounded in realistic workloads so the resulting speedups transfer to full-scale training.

\paragraph{Offline agent iteration and progressive validation.}
We run the mini-model over these samples to record per-rank inputs and layout metadata for the target operator.
Using these captured inputs, the coding agent iterates offline on a single device (or the participating peer group for distributed operators).
Under this setup, the profiler trace of each layer type in the mini-model closely matches that of the corresponding layer type in full-scale training.
Promising candidates are next evaluated end-to-end in the mini-model to verify layer-level gains on execution traces, and only candidates that pass this check run at full training scale to confirm end-to-end throughput.

\section{Evaluation}
\label{sec:eval}

We evaluate \dmodel across three large-scale MoE architectures, cluster sizes from 128 to 1,024 GPUs, and sequence lengths up to one million tokens. After outlining our experimental setup and evaluation metrics (Section~\ref{sec:eval-setup}), we examine weak and strong scaling up to 1,024 GPUs (Section~\ref{sec:eval-scaling}), compare end-to-end throughput against TorchTitan and Megatron-LM (Section~\ref{sec:eval-comparison}), evaluate long-context scaling from 8K to 1M tokens on 256 GPUs (Section~\ref{sec:eval-longctx}), and analyze steady-state compute-stream utilization and overlap breakdown (Section~\ref{sec:eval-overlap}).

\subsection{Experimental Setup}
\label{sec:eval-setup}

\paragraph{Cluster environment.}
All experiments are conducted on a multi-node GPU cluster with eight GPUs per node connected via high-bandwidth intra-node switched interconnect and multi-rail inter-node RDMA networking. Local host memory serves as the staging tier for contention-aware offloading and in-memory state snapshots, while a shared distributed filesystem stores persistent checkpoints.

\paragraph{Model workloads.}
Table~\ref{tab:eval-models} summarizes the three MoE models evaluated in our primary experiments. Together, they cover three representative sequence-mixing regimes in modern foundation models: Nex N3-266B (266B total, 13B active) combines SWA, CSA with an indexer, HCA, and manifold-constrained hyper-connections (mHC); Nex N2.6 shares the GLM-5.3-Flash~\cite{glm53flash} architecture (320B total, 18B active), interleaving KDA linear layers with KPool-indexed sparse attention and mHC; and GLM-5.3~\cite{glm53} (744B total, 40B active) pairs MLA with DeepSeek Sparse Attention (DSA).

\begin{table}[htbp]
  \caption{Summary of evaluated MoE model architectures. Layer counts list total decoder layers (dense prefix + MoE), and expert counts list routed experts with top-$k$ active routed plus shared experts per token.}
  \label{tab:eval-models}
  \centering\small
  \begin{tabularx}{\linewidth}{@{}lcccY@{}}
    \toprule
    \textbf{Model} & \textbf{Total / Active} & \textbf{Layers} & \textbf{Experts (Top-$k$)} & \textbf{Attention Type} \\
    \midrule
    Nex N3-266B & 266B / 13B & 43 (3+40) & 256 (6+1) & SWA (2 layers), CSA with indexer (21 layers), and HCA (20 layers) \\
    Nex N2.6 & 320B / 18B & 45 (3+42) & 288 (8+1) & Hybrid linear KDA (34 layers) and KPool-indexed sparse attention (11 layers) \\
    GLM-5.3 & 744B / 40B & 78 (3+75) & 256 (8+1) & MLA with DSA \\
    \bottomrule
  \end{tabularx}
\end{table}

\paragraph{Baselines.}
For end-to-end framework comparisons (Section~\ref{sec:eval-comparison}), we evaluate \dmodel against two established distributed training stacks. \textbf{Megatron-LM}~\cite{narayanan2021megatron} is a 3D-parallel and expert-parallel framework commonly used for large-scale LLM and MoE pretraining via pipeline (PP), tensor (TP), and expert parallelism. We note that Megatron-LM currently exhibits suboptimal performance on our evaluation hardware platform due to limited platform adaptation. \textbf{TorchTitan}~\cite{liang2025torchtitan} is a modular PyTorch training framework built around FSDP2 and DTensor for scalable sharded training. All frameworks are evaluated on Nex N3-266B at 8K context length under matched global batch sizes and BF16 precision.

\paragraph{Metrics.}
We evaluate training performance using two primary metrics: TGS and MFU. TGS (tokens/s/GPU) measures end-to-end training throughput and is computed over 20 steady-state training steps after warmup as the total number of processed tokens divided by the total elapsed time and the number of GPUs. MFU measures hardware compute efficiency as the ratio of achieved useful model computation to theoretical peak compute. We describe how we count useful model FLOPs in \Cref{sec:appendix-mfu}.

\subsection{Weak and Strong Scaling}
\label{sec:eval-scaling}

We evaluate weak and strong scaling from 256 to 1,024 GPUs across Nex N3-266B, Nex N2.6, and GLM-5.3 at 8K context length. In weak scaling, the number of tokens processed per GPU per step remains constant while the global batch size scales proportionally with the GPU count (1,024, 2,048, and 4,096 sequences at 256, 512, and 1,024 GPUs). In strong scaling, the global batch size is maintained at 4,096 sequences across 256, 512, and 1,024 GPUs, reducing the number of gradient accumulation steps as cluster size increases. Relative to the 256-GPU baseline, we define scaling efficiency at $N$ GPUs as the per-GPU throughput ratio $\mathrm{TGS}_N / \mathrm{TGS}_{256}$.

\begin{figure}[htbp]
  \centering
  \includegraphics[width=\linewidth]{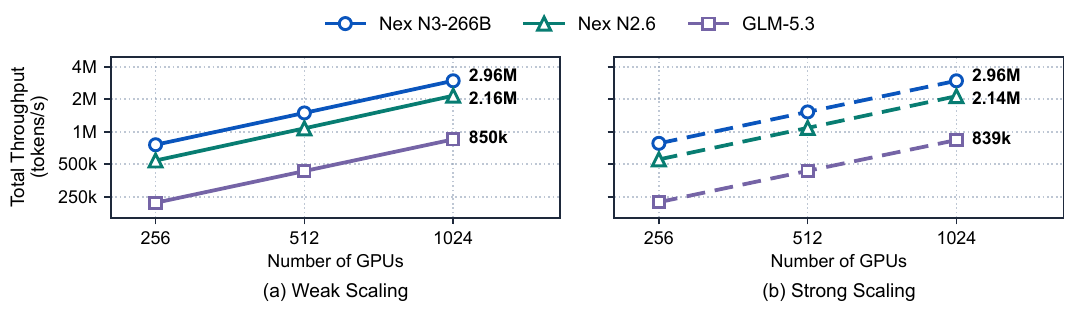}
  \caption{Aggregate cluster throughput (total tokens/s, $N \times \mathrm{TGS}$, log scale) from 256 to 1,024 GPUs under (a)~weak scaling and (b)~strong scaling across Nex N3-266B, Nex N2.6, and GLM-5.3 at 8K context length.}
  \label{fig:eval-scaling-throughput}
\end{figure}

\begin{figure}[htbp]
  \centering
  \includegraphics[width=\linewidth]{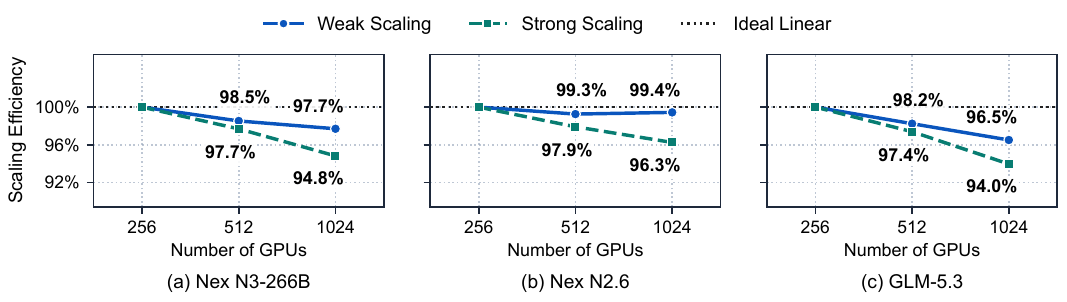}
  \caption{Weak and strong scaling efficiency relative to 256 GPUs from 256 to 1,024 GPUs across Nex N3-266B, Nex N2.6, and GLM-5.3 at 8K context length.}
  \label{fig:eval-scaling}
\end{figure}

\noindent\textbf{\dmodel achieves near-linear weak scaling up to 1,024 GPUs.}
As shown in Figures~\ref{fig:eval-scaling-throughput} and~\ref{fig:eval-scaling}, expanding the cluster by 4$\times$ from 256 to 1,024 GPUs delivers \textbf{97.7\%} weak scaling efficiency on Nex N3-266B (reaching 2.96M tokens/s total throughput), \textbf{99.4\%} on Nex N2.6 (2.16M tokens/s), and \textbf{96.5\%} on GLM-5.3 (850K tokens/s), with per-GPU throughput remaining near-constant across cluster sizes (the slight 0.1-point uptick from 512 to 1,024 GPUs on Nex N2.6 lies within normal steady-state measurement variation). Because overlap scheduling (explicit use-order prefetching and multi-buffered gradient reduction) hides parameter and gradient communication behind computation while SM-free all-gather and low-SM reduce-scatter avoid SM contention with concurrent compute kernels, scaling from 256 to 1,024 GPUs exposes minimal additional communication overhead.

\noindent\textbf{Strong scaling remains above 94\% across all three models.}
As shown in Figures~\ref{fig:eval-scaling-throughput} and~\ref{fig:eval-scaling}, under a constant global batch size (4,096 sequences), 1,024-GPU strong scaling efficiency reaches \textbf{94.8\%} on Nex N3-266B (2.96M tokens/s total throughput), \textbf{96.3\%} on Nex N2.6 (2.14M tokens/s), and \textbf{94.0\%} on GLM-5.3 (839K tokens/s). Across all three models, strong scaling trails weak scaling by 2.5 to 3.1 percentage points at 1,024 GPUs for an expected structural reason: halving the number of gradient accumulation steps at each doubling of cluster size reduces the local compute window available per step to amortize step-level synchronization, optimizer updates, and inter-node gradient reduction tails. Even under this tighter compute window, \dmodel sustains strong scaling efficiency above 94\% up to 744B parameters. Note that on GLM-5.3, strong scaling uses a larger FSDP shard size ($\mathrm{FSDP}=64$ versus $16$ in weak scaling) to accommodate the higher memory overhead under 4-step gradient accumulation at 256 GPUs, accounting for the slight throughput difference between weak and strong scaling at 1,024 GPUs (850K versus 839K tokens/s in Figure~\ref{fig:eval-scaling-throughput}).

\subsection{Comparison with Existing Frameworks}
\label{sec:eval-comparison}

Table~\ref{tab:eval-comparison} compares the end-to-end training throughput of \dmodel against TorchTitan~\cite{liang2025torchtitan} and Megatron-LM~\cite{narayanan2021megatron} on Nex N3-266B from 256 to 1,024 GPUs under matched 8K sequence length and global batch settings (global batch sizes of 1,024, 2,048, and 4,096 sequences at 256, 512, and 1,024 GPUs, corresponding to 32,768 tokens per GPU per step). For parallelism configurations, Megatron-LM uses 8-way pipeline parallelism with an interleaved one-forward-one-backward (1F1B) schedule with 2-way virtual pipeline parallelism ($\mathrm{PP}=8$, $\mathrm{VPP}=2$) and 8-way expert parallelism ($\mathrm{EP}=8$, $\mathrm{TP}=1$, $\mathrm{CP}=1$). Each pipeline replica processes 32 micro-batches per optimizer step. At 256/512/1,024 GPUs, the dense and expert data-parallel degrees are 32/64/128 and 4/8/16, respectively. Both \dmodel and TorchTitan adopt FSDP2 with expert parallelism at local micro-batch size 4, where FSDP shards all non-MoE modules and EFSDP applies FSDP2 sharding to MoE expert layers on top of EP. \dmodel uses $\mathrm{FSDP}=32$, $\mathrm{EP}=8$, and $\mathrm{EFSDP}=32$ across all cluster sizes. TorchTitan uses $\mathrm{EP}=8$ with $\mathrm{FSDP}=256/512/1{,}024$ and $\mathrm{EFSDP}=32/64/128$ across 256/512/1,024 GPUs; its parallelism configuration differs from \dmodel because TorchTitan enforces the constraint $\mathrm{FSDP}=\mathrm{EP}\times\mathrm{EFSDP}$.

\begin{table}[htbp]
  \captionsetup{skip=3pt}
  \caption{End-to-end per-GPU throughput (TGS, tokens/s/GPU) comparison on Nex N3-266B (8K context) across 256, 512, and 1,024 GPUs. The bottom two rows report \dmodel throughput speedup relative to each baseline at the corresponding cluster size.}
  \label{tab:eval-comparison}
  \centering\small
  \renewcommand{\arraystretch}{1.05}
  \setlength{\aboverulesep}{0.25ex}
  \setlength{\belowrulesep}{0.35ex}
  \begin{tabularx}{0.64\linewidth}{@{}l*{3}{>{\centering\arraybackslash}X}@{}}
    \toprule
    \textbf{Framework} & \textbf{256 GPUs} & \textbf{512 GPUs} & \textbf{1,024 GPUs} \\
    \midrule
    Megatron-LM & 1,123 & 1,132 & 1,107 \\
    TorchTitan & 1,392 & 1,366 & 1,358 \\
    \textbf{\dmodel} & \textbf{2,963} & \textbf{2,919} & \textbf{2,895} \\
    \midrule
    vs. TorchTitan & \textbf{2.13$\times$} & \textbf{2.14$\times$} & \textbf{2.13$\times$} \\
    vs. Megatron-LM & \textbf{2.64$\times$} & \textbf{2.58$\times$} & \textbf{2.62$\times$} \\
    \bottomrule
  \end{tabularx}
\end{table}

\noindent\textbf{\dmodel delivers consistent 2.13--2.14$\times$ speedup over TorchTitan.}
Across 256 to 1,024 GPUs, \dmodel maintains a steady 2.13--2.14$\times$ per-GPU throughput advantage over TorchTitan (Table~\ref{tab:eval-comparison}). Because both frameworks build on FSDP2 for parameter sharding and basic communication overlap, the gain comes from optimizations specific to \dmodel: decoupled dense and expert sharding avoids TorchTitan's coupled sharding constraint to keep non-MoE collectives within 32 ranks, while SM-free all-gather, low-SM reduce-scatter, unified megakernel EP, and high-performance backend kernels reduce SM contention and accelerate Nex N3-266B's diverse modules.

\noindent\textbf{\dmodel outperforms Megatron-LM by 2.58--2.64$\times$.}
Compared against Megatron-LM's conventional hybrid parallelism (PP, EP, and DP), \dmodel achieves 2.58--2.64$\times$ higher per-GPU throughput from 256 to 1,024 GPUs (Table~\ref{tab:eval-comparison}). Beyond platform adaptation differences, this advantage stems primarily from two aspects of \dmodel's execution paradigm: FSDP2's ZeRO-style sharding of parameters, gradients, and optimizer states provides substantially more available device memory, supporting a larger local micro-batch size (4 versus 1 in Megatron-LM) to improve compute utilization; meanwhile, overlapping parameter all-gather, gradient reduce-scatter, and megakernel EP token exchange with computation keeps communication off the critical path. Combined with high-performance backend kernels, \dmodel sustains more than double the throughput with near-constant per-GPU efficiency up to 1,024 GPUs.

\subsection{Long-Context Scaling}
\label{sec:eval-longctx}

To evaluate long-context scaling efficiency, we sweep sequence lengths from 8K to 1M tokens (8K, 32K, 64K, 256K, and 1M) on 256 GPUs across Nex N3-266B, Nex N2.6, and GLM-5.3 while maintaining a constant workload of 32,768 tokens per GPU per step (8M tokens per global step). Across all three models, context parallelism scales with sequence length: 8K and 32K use $\mathrm{CP}=1$ (local micro-batch sizes 4 and 1), 64K and 256K use intra-node $\mathrm{CP}=8$ (local micro-batch sizes 4 and 1), and 1M uses $\mathrm{CP}=64$ (local micro-batch size 2).

\begin{figure}[htbp]
  \centering
  \includegraphics[width=\linewidth]{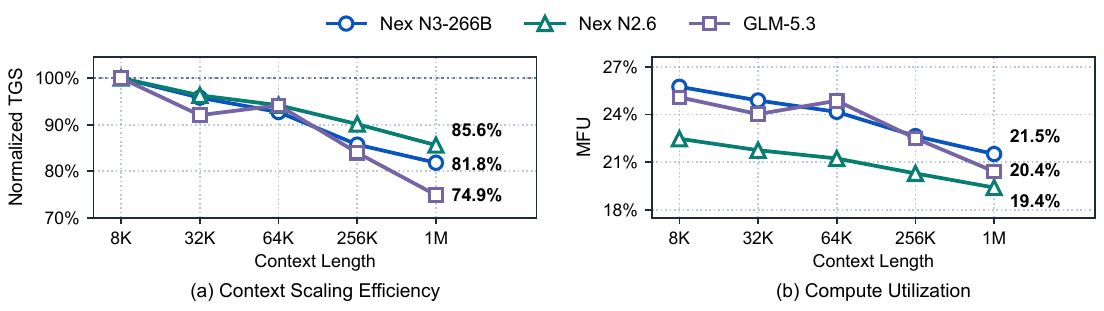}
  \caption{Long-context scaling from 8K to 1M tokens on 256 GPUs across Nex N3-266B, Nex N2.6, and GLM-5.3: (a) per-GPU throughput retention normalized to 8K performance, and (b) MFU.}
  \label{fig:eval-longctx}
\end{figure}

\begin{table}[htbp]
  \captionsetup{skip=3pt}
  \caption{Per-GPU throughput (TGS, tokens/s/GPU) from 8K to 1M context length on 256 GPUs at a constant workload of 32,768 tokens per GPU per step, together with 1M-to-8K throughput retention.}
  \label{tab:eval-longctx}
  \centering\small
  \renewcommand{\arraystretch}{1.05}
  \setlength{\aboverulesep}{0.25ex}
  \setlength{\belowrulesep}{0.35ex}
  \begin{tabularx}{\linewidth}{@{}l*{6}{>{\centering\arraybackslash}X}@{}}
    \toprule
     & \multicolumn{2}{c}{$\mathbf{CP}=\mathbf{1}$} & \multicolumn{2}{c}{$\mathbf{CP}=\mathbf{8}$} & $\mathbf{CP}=\mathbf{64}$ & \\
    \cmidrule(lr){2-3}\cmidrule(lr){4-5}\cmidrule(lr){6-6}
    \textbf{Model} & \textbf{8K} & \textbf{32K} & \textbf{64K} & \textbf{256K} & \textbf{1M} & \textbf{1M / 8K} \\
    \midrule
    Nex N3-266B & 2,992 & 2,866 & 2,773 & 2,564 & 2,448 & \textbf{81.8\%} \\
    Nex N2.6    & 2,117 & 2,038 & 1,993 & 1,907 & 1,812 & \textbf{85.6\%} \\
    GLM-5.3     & 858   & 790   & 808   & 720   & 642   & \textbf{74.9\%} \\
    \bottomrule
  \end{tabularx}
\end{table}

\noindent\textbf{\dmodel retains 74.9--85.6\% of 8K throughput at 1M tokens.}
As shown in Figure~\ref{fig:eval-longctx} and Table~\ref{tab:eval-longctx}, when the sequence length increases by 128$\times$ from 8K to 1M tokens, \textbf{Nex N2.6 retains 85.6\%} of its 8K throughput, \textbf{Nex N3-266B retains 81.8\%}, and \textbf{GLM-5.3 retains 74.9\%}, corresponding to 19.4\%, 21.5\%, and 20.4\% MFU at 1M tokens, respectively. This difference across models stems from two factors: attention mechanisms differ in their computational and communication overhead at long sequence lengths, and training on packed variable-length sequences introduces cross-rank attention load imbalance, because a single contiguous 1M-token sequence incurs substantially higher attention cost than multiple short sequences packed to the same total length. Under \dmodel's dependency-aware CP design (Section~\ref{sec:cp}), Nex N2.6 achieves the highest retention because its 34 KDA linear attention layers exhibit linear computational complexity and exchange only compact, length-independent boundary states across ranks, minimizing sensitivity to both sequence length and packed document length variation. On Nex N3-266B, sliding-window, compressed sparse, and heavily compressed attention substantially reduce 1M-token KV transfer volume and overlap KV gathers with local computation under the unified zigzag layout, while chunked intermediate computation prevents indexer score tables and vocabulary logits from exceeding device memory capacity. On GLM-5.3, 78 layers of sparse latent attention (MLA with DSA) over 744B parameters incur higher long-range attention computation, greater sensitivity to packed-sequence load imbalance, and heavier inter-node CP communication at 1M tokens, yet still maintain 74.9\% of the 8K throughput. Notably, GLM-5.3 exhibits a modest throughput increase from 32K to 64K (790 to 808 TGS), as transitioning from $\mathrm{CP}=1$ (micro-batch size 1) to intra-node $\mathrm{CP}=8$ (micro-batch size 4) introduces minimal intra-node CP overhead while improving cross-sample load balance across packed sequences and MoE routing.

\subsection{Compute-Stream Utilization and Overlap Breakdown}
\label{sec:eval-overlap}

\begin{figure}[htbp]
  \centering
  \includegraphics[width=\linewidth]{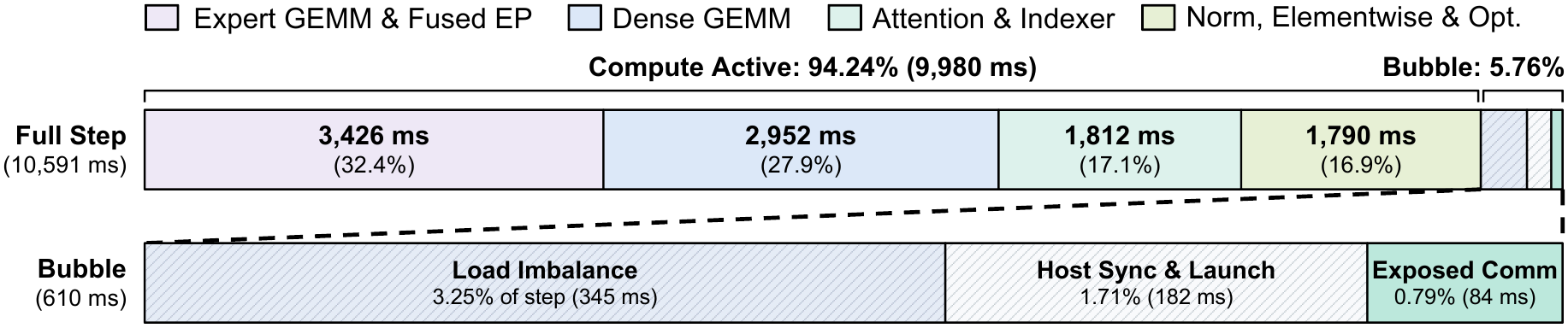}
  \caption{Steady-state training step breakdown on the main GPU compute stream for Nex N3-266B (128 GPUs, 8K context, BF16, global batch size 512, $\mathrm{EP}=8$), averaged across all 128 GPUs. Top: full step duration (10,591\,ms) showing 94.24\% active compute time across core matrix, attention, and auxiliary kernels. Bottom: expanded view of the remaining 5.76\% (610\,ms) bubble, where exposed communication accounts for only 0.79\% of total step time.}
  \label{fig:eval-overlap}
\end{figure}

To inspect how effectively \dmodel hides communication at the step level, Figure~\ref{fig:eval-overlap} breaks down the main GPU compute stream over a steady-state training step on Nex N3-266B (128 GPUs, 8K context, BF16, global batch size 512, $\mathrm{EP}=8$), averaged across all 128 GPUs. Here, compute-stream utilization measures the fraction of step time during which the main compute stream actively executes compute kernels, directly reflecting communication and synchronization bubbles. Across the steady-state step, \dmodel sustains 94.24\% compute-stream utilization, dominated by core matrix and attention workloads (expert GEMM with fused EP, dense GEMM, and attention/indexer kernels) alongside normalization, elementwise, and optimizer operations. Because FSDP2 parameter and gradient collectives (Section~\ref{sec:fsdp}) and pipelined megakernel EP token exchanges (Section~\ref{sec:ep}) execute asynchronously off the critical path without occupying compute SMs, compute kernels run nearly continuously throughout the step.

Inspecting the detailed breakdown of the remaining 5.76\% bubble further clarifies the source of residual idle time. Crucially, exposed communication accounts for only 0.79\% of total step time, demonstrating that \dmodel's overlap scheduling hides nearly all collective transfers. Over half of the remaining idle time instead stems from load imbalance (3.25\% of step time) across variable-length packed sequences and dynamic MoE routing, followed by host synchronization and launch overhead (1.71\%). Together, these trace results directly explain the scaling efficiency and framework speedups in Sections~\ref{sec:eval-scaling}--\ref{sec:eval-longctx}, confirming that \dmodel effectively removes exposed communication as the primary step-time bottleneck.
\section{Lessons for MoE Model Training}
\label{sec:lessons}

Choosing an effective multi-dimensional parallelism strategy for large-scale MoE training requires balancing device memory, communication overlap, and kernel efficiency across model architectures, sequence lengths, and cluster scales. Drawing on our experience training Nex N3-30B, Nex N3-266B, Nex N2.6, and GLM-5.3 across up to 1,024 GPUs and 1M-token contexts, this section discusses the trade-offs among parallelism dimensions, why tensor parallelism and pipeline parallelism are generally not recommended unless required by memory or scale constraints, and why combining FSDP2, EP, and CP suffices for most modern MoE workloads.

\subsection{Tensor Parallelism Is Not Well Suited for MoE Training}
\label{sec:lessons-tp}

Tensor parallelism is well suited to large dense models, where wide feed-forward blocks and attention projections concentrate parameters and computation into massive matrices that benefit from intra-layer splitting to fit in memory while retaining high GEMM efficiency. In MoE models, however, weighing the trade-offs across both the MoE and dense (non-MoE) components shows that TP is generally less favorable than combining EP, FSDP2, and CP, and is best avoided unless needed.

\paragraph{EP is better suited than TP for MoE training.}
In modern MoE architectures, the vast majority of parameters reside in fine-grained routed experts rather than wide dense feed-forward blocks (for example, routed experts account for 96.9\% of the 266B parameters in Nex N3-266B, distributed across 256 experts). Expert parallelism partitions these experts across GPUs along the expert dimension, naturally fulfilling the parameter- and compute-partitioning role that TP serves on dense feed-forward layers. Because fine-grained routed experts already have narrow per-expert intermediate dimensions, applying TP on top of EP slices expert projections further into smaller GEMM shapes that are more prone to memory-bandwidth bottlenecks, while also introducing additional interconnect contention alongside EP token routing.

\paragraph{FSDP2 provides sufficient sharding for dense layers without critical-path communication.}
For the remaining dense (non-MoE) modules, including attention projections, dense prefix layers, and embeddings, TP and FSDP2 present distinct trade-offs. TP splits each linear operation across ranks, which can lower single-layer activation footprint, but its activation collectives lie directly on the computation critical path and require finer-grained GEMM execution to overlap communication. By contrast, because dense layers account for only a small share of total parameters in MoE models, FSDP2 already provides sufficient parameter and optimizer-state sharding. Moreover, FSDP2 gathers static weights that have no data dependency on the preceding layer's activations, allowing transfers to be prefetched and overlapped with computation off the critical path while preserving full GEMM shapes; long-sequence attention activations are further partitioned by CP. Consequently, for MoE models we generally recommend avoiding TP unless a single layer's parameters or single-token activation state cannot fit on one GPU even under full sharding, which rarely arises up to 744B parameters on modern datacenter GPUs.

\subsection{Pipeline Parallelism Only Pays Off at Very Large Scales}
\label{sec:lessons-pp}

Pipeline parallelism has traditionally served two purposes in large-scale training: partitioning model layers across nodes to reduce per-GPU memory consumption, and shrinking the data-parallel communication domain. Once FSDP2 and EP shard model states aggressively (Section~\ref{sec:lessons-recipe}), however, the additional static-memory reduction from PP is modest relative to its scheduling and architectural trade-offs. Consequently, PP's primary remaining advantage is its effectiveness in shrinking the DP communication domain and limiting DP degree, a benefit that becomes impactful only when cluster scale is large enough for wide DP collectives or global batch size growth to bottleneck training. Until cluster scale reaches that regime, PP therefore offers limited practical benefit and is generally not recommended.

\paragraph{Trade-offs and drawbacks of pipeline parallelism.}
Introducing PP carries three notable penalties for modern MoE training:
\begin{itemize}
  \item \textbf{Activation memory asymmetry:} Although each pipeline stage stores parameters only for its assigned layers, early stages must retain activations for as many in-flight micro-batches as there are pipeline stages ($d_{\mathrm{PP}}$). As a result, PP does not reduce peak activation memory on early stages and often forces smaller local micro-batch sizes (e.g., micro-batch size 1 in Megatron-LM versus 4 under FSDP2 in Section~\ref{sec:eval-comparison}).
  \item \textbf{Pipeline bubbles:} Fill-and-drain bubbles reduce utilization whenever the number of micro-batches per data-parallel group is limited, such as under strong scaling or on large clusters.
  \item \textbf{Stage imbalance on non-uniform models:} Modern foundation models combine vision encoders, dense prefix layers, diverse sparse and linear attention mechanisms, and arbitrary layer counts (such as 43 layers in Nex N3-266B and 45 in Nex N2.6) that do not divide evenly across pipeline stages. Maintaining balanced stage partitions adds engineering overhead as architectures evolve and complicates long-context training with variable-length packed sequences.
\end{itemize}
Consequently, until cluster scale reaches the multi-thousand-GPU regime where DP scaling and communication domains become limiting (Section~\ref{sec:lessons-recipe}), these scheduling and load-balancing penalties typically outweigh PP's benefits.

\subsection{FSDP2, EP, and CP Are Enough for Most MoE Training Workloads}
\label{sec:lessons-recipe}

Across most current MoE training regimes (from 30B to 744B parameters and 8K to 1M-token contexts), combining FSDP2, EP, and progressive CP covers the primary memory and scaling requirements.

\paragraph{Runtime per-GPU model memory under FSDP2 and EP.}
Let $P_{\mathrm{dense}}$ and $P_{\mathrm{moe}}$ denote the total parameter counts of non-MoE modules and routed MoE experts, respectively, and let $P_{\mathrm{dense}}^{(\ell)}$ and $P_{\mathrm{moe}}^{(\ell)}$ denote the corresponding parameter counts of a single active MoE layer. Let $c_{\mathrm{state}}$ denote the persistent state bytes per parameter (parameters, gradients, and optimizer states, typically 16--18 bytes under mixed-precision AdamW), and let $c_{\mathrm{runtime}}$ denote the transient buffer bytes per all-gathered parameter for active and prefetched BF16 weights together with unsharded gradients awaiting reduce-scatter (typically 6--8 bytes). With non-MoE FSDP shard degree $d_{\mathrm{FSDP}}$, expert parallelism degree $d_{\mathrm{EP}}$, and expert FSDP shard degree $d_{\mathrm{EFSDP}}$, the runtime model memory per GPU is:
\begin{equation}
  M_{\mathrm{model}} =
  \underbrace{c_{\mathrm{state}} \left( \frac{P_{\mathrm{dense}}}{d_{\mathrm{FSDP}}} + \frac{P_{\mathrm{moe}}}{d_{\mathrm{EP}} \cdot d_{\mathrm{EFSDP}}} \right)}_{\text{persistent sharded states}}
  +
  \underbrace{c_{\mathrm{runtime}} \left( P_{\mathrm{dense}}^{(\ell)} + \frac{P_{\mathrm{moe}}^{(\ell)}}{d_{\mathrm{EP}}} \right)}_{\text{all-gathered active-layer buffers}}.
  \label{eq:fsdp-ep-mem}
\end{equation}
Equation~\eqref{eq:fsdp-ep-mem} highlights two complementary effects during execution. First, because $P_{\mathrm{moe}} \gg P_{\mathrm{dense}}$ in MoE models, the product $d_{\mathrm{EP}} \cdot d_{\mathrm{EFSDP}}$ compresses the dominant persistent state close to its practical limit. Second, when an MoE layer is all-gathered for forward or backward computation, its dense weights ($P_{\mathrm{dense}}^{(\ell)}$) are materialized in full on each GPU while its routed experts ($P_{\mathrm{moe}}^{(\ell)}$) are materialized across a single EP group, contributing $P_{\mathrm{moe}}^{(\ell)} / d_{\mathrm{EP}}$ per GPU. Notably, whereas $d_{\mathrm{FSDP}}$ and $d_{\mathrm{EFSDP}}$ reduce only persistent sharded states, $d_{\mathrm{EP}}$ shrinks both persistent MoE states and the runtime all-gathered layer footprint. On Nex N3-266B ($P_{\mathrm{moe}} \approx 257.7\text{B}$, $P_{\mathrm{dense}} \approx 8.3\text{B}$, with $P_{\mathrm{moe}}^{(\ell)} \approx 6.44\text{B}$ and $P_{\mathrm{dense}}^{(\ell)} \approx 0.14\text{B}$ per MoE layer), setting $d_{\mathrm{FSDP}}=32$, $d_{\mathrm{EP}}=8$, and $d_{\mathrm{EFSDP}}=32$ ($d_{\mathrm{EP}} \cdot d_{\mathrm{EFSDP}} = 256$) reduces persistent per-GPU model state to roughly 1.27B parameter-equivalents (roughly 19--21\,GiB, less than 0.5\% of the full model) and bounds the active all-gathered layer footprint to roughly 0.95B parameters per GPU (roughly 5--7\,GiB of transient buffers, compared to roughly 37--49\,GiB without EP). Equation~\eqref{eq:fsdp-ep-mem} also shows why decoupling $d_{\mathrm{FSDP}}$ from $d_{\mathrm{EP}} \cdot d_{\mathrm{EFSDP}}$ is effective: because $P_{\mathrm{dense}}$ is already small, a moderate $d_{\mathrm{FSDP}}$ (typically 16--64) suffices to compress non-MoE model states without expanding dense collectives across the entire cluster as in coupled frameworks enforcing $\mathrm{FSDP}=\mathrm{EP}\times\mathrm{EFSDP}$ (Section~\ref{sec:eval-comparison}).

\paragraph{Practical configuration guidelines.}
To apply this strategy effectively in practice, three guidelines stand out. First, place EP within the highest-bandwidth interconnect domain available (for example, intra-node $\mathrm{EP}=8$ in our 8-GPU-per-node cluster, expanding across nodes only when expert counts or memory demands require it) to minimize token-routing latency, while using FSDP ($d_{\mathrm{FSDP}}$) for non-MoE sharding and EFSDP ($d_{\mathrm{EFSDP}}$) for MoE expert sharding independently and scaling replicas outward via data-parallel replication. Second, enable CP progressively with sequence length ($\mathrm{CP}=1$ for 8K--32K, intra-node $\mathrm{CP}=8$ for 64K--256K, and inter-node $\mathrm{CP}=64$ at 1M tokens) with the core criterion of keeping the per-GPU local sequence length ($\mathrm{MBS} \times S / d_{\mathrm{CP}}$ for sequence length $S$ and local micro-batch size $\mathrm{MBS}$) constant to maintain stable activation memory. Because CP degree and local micro-batch size can be co-adjusted under this constraint, expanding CP can sometimes outperform a smaller CP by distributing computationally heavy sequences more evenly across GPUs and mitigating load imbalance. Third, because Equation~\eqref{eq:fsdp-ep-mem} leaves activations, rather than model states, as the primary memory constraint, remaining peak-memory pressure under large local micro-batches or long contexts can be addressed through selective activation checkpointing, contention-aware offloading, and chunked intermediate computation.

\paragraph{Limits.}
At the same time, it is important to recognize the scaling boundary of combining FSDP2, EP, and CP without TP or PP: every rank outside the CP group acts as a data-parallel rank ($N_{\mathrm{DP}} = N_{\mathrm{GPU}} / d_{\mathrm{CP}}$). Because each data-parallel rank requires at least one local micro-batch per step (and enough local computation to overlap parameter collectives), scaling to very large GPU counts expands the DP communication domain and forces the global batch size to increase alongside cluster size. At scales of many thousands or tens of thousands of GPUs, where further increasing global batch size harms convergence or per-GPU compute windows become too narrow to hide wide FSDP collectives, PP becomes valuable for shrinking the DP communication domain and reducing $N_{\mathrm{DP}}$ by a factor of $d_{\mathrm{PP}}$ without enlarging global batch size, while trading wide collective communication for point-to-point stage transfers. Below that scale (such as training up to 744B MoE models across 256--1,024 GPUs), however, FSDP2, EP, and CP together suffice while delivering higher memory efficiency, larger local micro-batches, and simpler execution.
\section{Conclusion}
\label{sec:conclusion}

In this report, we presented \dmodel, a distributed training framework designed for coordinated communication overlap across multi-dimensional parallelism while keeping model definitions independent of backend optimizations. Rather than hiding transfers within a single parallelism dimension, \dmodel coordinates FSDP2 (with SM-free all-gather, low-SM multi-buffered reduce-scatter, unified memory pool sharing, and use-order prefetching), dependency-aware context parallelism with chunked intermediate computation and balanced vision encoding, pipelined and unified megakernel expert parallelism with dynamic hot expert replication, contention-aware offloading with flexible selective activation checkpointing, and an in-place fault recovery subsystem. Through external parallelization configuration and a configuration-driven backend dispatcher, \dmodel provides clean, isolated interfaces that allow both engineers and coding agents to iterate on architectures and high-performance kernels without modifying core training logic. Evaluated across three large-scale MoE architectures up to 744B parameters, \dmodel achieves 96.5--99.4\% weak scaling efficiency and 94.0--96.3\% strong scaling efficiency from 256 to 1,024 GPUs (97.7\% and 94.8\% on Nex N3-266B), delivers 2.13--2.14$\times$ and 2.58--2.64$\times$ higher per-GPU throughput than TorchTitan and Megatron-LM on Nex N3-266B, retains 74.9--85.6\% of 8K throughput at 1M-token contexts on 256 GPUs, and sustains 94.2\% compute-stream utilization with only 0.79\% exposed communication in steady-state training traces. In production, \dmodel has powered the pretraining of Nex N3-30B and Nex N3-266B, as well as the post-training of Nex N2.6, informing the practical MoE parallelism lessons distilled in this report.

\phantomsection
\addcontentsline{toc}{section}{References}
\bibliographystyle{unsrtnat}
\bibliography{bib}

\clearpage
\appendix
\section{Supplementary Material}
\label{sec:appendix}

\subsection{Model FLOPs Utilization}
\label{sec:appendix-mfu}

\paragraph{Metric and counting convention.}
We report MFU for BF16 training. Let $F$ denote the useful model FLOPs for the global batch within a measurement interval, $G$ the number of GPUs, $P$ the dense BF16 peak throughput per GPU in FLOP/s, and $\Delta t$ the elapsed wall-clock time in seconds (taken as the maximum across ranks). \dmodel computes MFU as
\begin{equation}
\mathrm{MFU}(\%) = 100\,\frac{F}{G P \Delta t}.
\label{eq:dmodel-mfu}
\end{equation}
We count one multiply-add as two FLOPs. A trainable $a \times b$ linear projection contributes $6ab$ FLOPs per token (covering forward, input-gradient, and weight-gradient matrix multiplications); a trainable indexer projection with detached inputs contributes $4ab$; and a frozen indexer projection contributes $2ab$. The numerator counts useful model computation on unpadded text tokens and excludes activation recomputation, optimizer updates, collective communication, and top-$k$ selection, all of which contribute to $\Delta t$.

\paragraph{Unified decomposition over packed inputs.}
Let $L_i$ denote the length of the $i$-th contiguous document segment in a packed batch, with attention resetting at each segment boundary. Define the total token count $T = \sum_i L_i$ and the quadratic segment-length sum $Q = \sum_i L_i^2$. \dmodel collects these segment statistics prior to context-parallel splitting and aggregates them across data-parallel replicas so each token is counted once. Across all three evaluated architectures, the total useful model FLOPs decompose uniformly into a token-linear term and a segment-dependent term:
\begin{equation}
F = \big(U + A_{\mathrm{mix}} + A_{\mathrm{idx}}\big)\,T + F_{\mathrm{seq}}(\{L_i\}),
\label{eq:dmodel-flops-unified}
\end{equation}
where the shared SwiGLU feed-forward (FFN), MoE, and output-head contribution per token is
\begin{equation}
U = 18h\,\big[n_d w_d + n_m (k_e + n_s) w_e\big] + 6hV,
\label{eq:dmodel-ffn}
\end{equation}
for hidden width $h$, vocabulary size $V$, $n_d$ dense FFN layers of intermediate width $w_d$, and $n_m$ MoE layers activating $k_e$ routed experts and $n_s$ shared experts of width $w_e$. The remaining terms account for per-token sequence-mixer projections and linear-time operators ($A_{\mathrm{mix}}$), per-token indexer projections ($A_{\mathrm{idx}}$), and segment-level attention and indexer pair scoring ($F_{\mathrm{seq}}(\{L_i\})$).

\paragraph{Model-specific accounting rules.}
Table~\ref{tab:appendix-mfu} summarizes how Equation~\eqref{eq:dmodel-flops-unified} specializes to each evaluated architecture:
\begin{itemize}
  \item \textbf{Nex N3-266B.} All 43 layers include fixed-window local attention, combined with 21 CSA layers and 20 HCA layers. Per-token CSA attention uses the capped mean number of selected compressed keys, detached CSA indexer projections and selected-score gradients are charged at $4\times$, and both HCA compressed-pair attention and CSA indexer pair scoring scale linearly with $Q$.
  \item \textbf{Nex N2.6.} Sharing the GLM-5.3-Flash architecture, its 34 KDA linear attention layers (projections, short causal convolutions, and recurrent state updates) and mHC stream mappings scale purely linearly with $T$. Across the 11 KPool-DSA layers, frozen pool-indexer scoring ($2\times$) and capped top-pool attention ($6\times$) are accumulated per document segment length $L_i$.
  \item \textbf{GLM-5.3.} Absorbed MLA preserves the total projection FLOPs of its expanded form across all 78 layers ($6\times$), while 21 layers compute fresh indices with frozen indexer projections ($2\times$) and pair scoring scaling with $Q$. Main sparse attention caps selected keys per query at $k = \min(2{,}048, \lfloor \ell \rfloor)$ using the token-weighted segment length $\ell = Q / T$, yielding $N = T k\,[1 - k/(2\ell)]$ selected pairs charged at $6\times$.
\end{itemize}

\clearpage

\noindent\begin{minipage}{\linewidth}
  \captionsetup{skip=3pt,hypcap=false}
  \captionof{table}{Unified MFU FLOPs accounting breakdown across the three evaluated MoE architectures under Equation~\eqref{eq:dmodel-flops-unified}. Multipliers ($6\times$, $4\times$, $2\times$) follow the linear-projection convention above.}
  \label{tab:appendix-mfu}
  \centering\small
  \renewcommand{\arraystretch}{1.05}
  \setlength{\aboverulesep}{0.25ex}
  \setlength{\belowrulesep}{0.35ex}
  \begin{tabularx}{\linewidth}{@{}l>{\raggedright\arraybackslash}p{0.21\linewidth}YY@{}}
    \toprule
    \textbf{Model} & \textbf{Mixer Layers} & \textbf{Token-Linear Terms ($A_{\mathrm{mix}} + A_{\mathrm{idx}}$)} & \textbf{Segment-Dependent Term $F_{\mathrm{seq}}(\{L_i\})$} \\
    \midrule
    Nex N3-266B & 2 SWA, 21 CSA, 20 HCA (43 total) & MLA and compressor projections, fixed-window and capped CSA attention ($6\times$); detached CSA indexer projections ($4\times$) & HCA compressed-pair attention ($6\times$) and CSA indexer pair scoring ($\propto Q$) \\
    Nex N2.6    & 34 KDA, 11 KPool-DSA (45 total)  & KDA projections, short convolutions, recurrent updates, MLA projections, and mHC stream mappings ($6\times$); frozen KPool-DSA indexer projections ($2\times$) & Per-segment KPool-DSA top-pool attention ($6\times$) and frozen pool-indexer scoring ($2\times$) over $\{L_i\}$ \\
    GLM-5.3     & 78 MLA + DSA (21 indexers)       & Expanded-equivalent MLA projections across 78 layers ($6\times$); frozen DSA indexer projections across 21 layers ($2\times$) & 21-layer frozen indexer pair scoring ($\propto Q$, $2\times$) and 78-layer sparse MLA over capped pairs ($N$, $6\times$) \\
    \bottomrule
  \end{tabularx}
\end{minipage}

\end{document}